\documentclass[a4paper]{cas-sc}
\usepackage[numbers,sort&compress]{natbib}
\AtBeginDocument{\hypersetup{colorlinks=true,linkcolor=blue,citecolor=blue,urlcolor=blue}}
\usepackage[pagewise]{lineno}
\usepackage{mathrsfs}
\usepackage{mathtools, amssymb,amsmath,euscript, amsthm, amsfonts, amssymb, enumerate}
\usepackage{graphicx}
\usepackage{subfigure}
\usepackage{epstopdf}
\usepackage{CJK,CJKnumb}
\usepackage{color}
\usepackage[section]{placeins}
\usepackage{caption}
\usepackage{url}
\usepackage{float}
\usepackage{tabularx}
\usepackage[ruled,linesnumbered]{algorithm2e}
\usepackage{booktabs}
\usepackage{diagbox}   
\usepackage{booktabs} 
\usepackage{multirow}

\newtheorem{theorem}{Theorem}
\newtheorem{lemma}{Lemma}
\newtheorem{remark}{Remark}
\newtheorem{example}{Example}
\newtheorem{assumption}{Assumption}

\newtheorem{corollary}{Corollary}

\newtheorem{definition}{Definition}

\def\tsc#1{\csdef{#1}{\textsc{\lowercase{#1}}\xspace}}
\tsc{WGM}
\tsc{QE}
\tsc{EP}
\tsc{PMS}
\tsc{BEC}
\tsc{DE}

\begin{document}
	
	\let\WriteBookmarks\relax
	\def\floatpagepagefraction{1}
	\def\textpagefraction{.001}
	\shorttitle{  Causal Inference of  Conditional Average Effects for Three-level Designs}
	
	\shortauthors{Qiuying Chen et al.}
	
	\title [mode = title]{  Causal Inference of Conditional Average Main and Interaction Effects for Full Factorial Designs with Three Levels }
	
	\tnotemark[1]
	
	\tnotetext[1]{The work was supported by the National Natural Science Foundation of China (12561047) and  the Xinjiang Talent Development Fund (XJRC-2025-KJ-PY-KJLJ-108).}
	
	\author[a]{Qiuying Chen}[style=chinese]
	\address[a]{College of Mathematics and System Science, Xinjiang University,  Urumqi 830046, China}
	
	\author[a]{Zhiming Li}[style=chinese]\cormark[1]
	\ead{Corresponding author at:  zmli@xju.edu.cn.}

		\author[a]{Zhi Li}[style=chinese]

\begin{abstract}
This paper develops causal inference for conditional average effects in three-level full factorial designs, using potential outcomes to identify and estimate heterogeneous treatment effects. We first propose the definitions of conditional average main effects (CAMEs) and conditional average interaction effects (CAIEs) between two factors for three-level designs using Kronecker products and permutation matrices. The causal estimation of CAMEs and CAIEs is then obtained under equal-replication complete randomization. In addition, we establish finite-sample unbiasedness, exact variance decompositions, conservative Neymanian variance estimators, and asymptotic normality, providing standardized statistics with limiting variances bounded above by unity. Numerical simulations verify these theoretical properties, 
while two real experimental datasets  illustrate how the framework uncovers conditional sign reversals, intermediate-level extrema, and interaction heterogeneity missed by traditional analysis of variance and two-level designs.
\end{abstract}
\maketitle
 
\section{Introduction} \label{sec:intro}
{Factorial designs proposed by Fisher \citep{fisher1923,fisher1935} have been widely applied in agriculture \citep{yang2026microbial,benadjila2026sustainable,wang2026optimization}, biomedicine \citep{kadam2026design,parichehreh2026fractional}, and industrial engineering \citep{speretta2026dewatering,markandeya2026solvent}.  Traditional analyses primarily rely on analysis of variance, linear regression, and response surface methodology. Although the existing methods can effectively estimate various order effects, statistical inferences mainly rely on distributional assumptions or the specified models \citep{wu2009experiments,box1951response}. Another limitation is that factor effects are typically interpreted as model coefficients or statistical associations,  and cannot directly support causal conclusions \citep{holland1986statistics}. To solve the problem, \citet{neyman1990application} introduced potential outcomes and randomization-based inference in agricultural experiments, and defined causal effects as comparisons between potential outcomes of the same unit under different treatments. Because unit-level individual effects are generally not identifiable, the inferential target shifts to the average causal effect in a finite population under the stable unit treatment value assumption (SUTVA) \citep{Rubin1978, Rubin1980}.  Applying the potential outcomes framework to factorial designs allows combinations of factor levels to be treated as distinct treatments, \citet{dasgupta2015causal} systematically established randomization-based causal inference for two-level factorial designs. Subsequent research extended this framework to covariate adjustment \citep{rubin1974estimating,cox1982randomization,imbens2015causal,lin2013agnostic,zhao2021covariate,zhao2021regression}, distributional treatment effects \citep{oka2026regression}, missing outcomes \citep{heng2026design}, fractional factorial designs \citep{pashley2023fractional}, blocked designs \citep{bai2024matched,zhu2025lasso}, orthogonal designs \citep{heckman2022causal}, and split-plot designs \citep{zhao2022reconciling}.

Although average causal effects are easy to identify under some weak conditions, they usually tend to ignore the heterogeneity of finite populations, and what is averaged out is exactly the information most needed for decision-making.  For example, the average causal effect of the drug may be close to zero, but it may be highly effective for specific biomarker subgroups and harmful to another subgroup. \citet{zhao2021regression} proposed the definitions of conditional main effect and extended them to conditional $k$th-order factorial effects of two-level full designs. In an experiment with $N$ units, consider a $2^K$ design with $K$ binary factors, denoted by $k=1,\ldots, K$; each factor has two levels, 0 and 1. There are totally $Q=2^K$ treatment combinations, denoted by $(z_1,\ldots, z_K)$, where $z_k=0,1$. Let $Y_i(z_1,\ldots, z_K)$ be the potential outcome of unit $i(i=1,\ldots, N)$ if assigned to the level combination $(z_1,\ldots, z_K)$ and $\overline{Y}(z_1,\ldots, z_K)=\frac{1}{N}\sum_{i=1}^NY_i(z_1,\ldots, z_K)$ be the finite-population average for fixed $(z_1,\ldots, z_K)$. When the levels $z_2,\ldots, z_K$ of  factors $2$ to $K$ are fixed, $\tau_{1|(z_2,\ldots, z_K)}=\overline{Y}(1,z_2,\ldots, z_K)-\overline{Y}(0,z_2,\ldots, z_K)$ is called the conditional main effect of factor 1. The advantage of the conditional effect is that it restores the causal effect from an average value to a function that varies with conditions, supporting heterogeneity identification.}  In recent years, subsequent research extended to causal interaction analysis 
\citep{egami2019causal}, instrumental variable estimation with noncompliance \citep{blackwell2017instrumental}, estimand specification for factorial trials \citep{kahan2022estimands}, and quasi-experimental designs \citep{xu2026factorial}.

\begin{center}
    \captionof{table}{Group means and standard deviations of small yellow follicle counts in 58-week-old Beijing You chickens. }
    \label{tab:layer}
    \begin{tabular*}{\linewidth}{@{\extracolsep{\fill}}l|ccc@{}}
       \hline
        \diagbox{Ca ($z_1$)}{NPP ($z_2$)} & $0.31\%$ ($z_2=0$) & $0.36\%$ ($z_2=1$) & $0.41\%$ ($z_2=2$) \\
         \hline
        $3.0\%$ ($z_1=0$) & $16.00 \pm 6.56$ & $10.00 \pm 5.77$ & $10.75 \pm 7.09$ \\
        $3.4\%$ ($z_1=1$) & $8.25 \pm 8.18$  & $25.75 \pm 4.34$ & $20.75 \pm 3.50$ \\
        $3.8\%$ ($z_1=2$) & $9.50 \pm 8.81$  & $25.00 \pm 7.07$ & $19.50 \pm 5.45$ \\
        \hline
    \end{tabular*}
\end{center}

However, when two levels are insufficient to characterize nonlinear factor--response relationships, multi-level designs become necessary, among which three-level designs are the most widely used. For instance, \citet{yan2026calcium} investigated the effects of dietary calcium (Ca) and non-phytate phosphorus (NPP), each at three dose levels, { denoted by $z_1$ and $z_2$ for $z_1,z_2=0,1,2$, on ovarian follicular development in 58-week-old Beijing You chickens. Table~\ref{tab:layer} reports the mean number of small yellow follicles ($6$--$8$~mm in diameter) across the nine level combinations, and reveals pronounced conditional heterogeneity obscured by marginal summaries.} Specifically, increasing Ca from 3.0\% to 3.4\% and 3.8\% reduces the mean follicle count at $\text{NPP}=0.31\%$, whereas it substantially increases the count, with a clear peak at the intermediate Ca level when $\text{NPP}=0.36\%$ or $0.41\%$. Conditional average effects defined for two-level designs compare only two endpoints and therefore cannot capture such intermediate-level extrema, non-monotonic dose responses, or conditional sign reversals across dose combinations in two- or higher-factor experiments. { Existing studies on three-level designs have largely focused on orthogonal arrays and fractional factorial designs \citep{taguchi1987system, mukerjee2006modern}. Even in conditional main-effect analyses, three-level factors are typically represented through model-based linear--quadratic systems rather than direct conditional contrasts \citep{wu2018fresh}. Within the potential outcomes framework,  \citet{mukerjee2018using} investigated finite-population causal contrasts and causal interactions in general multi-level factorial experiments. However,} a systematic randomization-based inference methodology explicitly targeting conditional average main and interaction causal effects in $3^K$ designs, together with unified algebraic contrast constructions, remains underdeveloped. This gap is particularly salient in practical experiments, where low, medium, and high dose levels carry distinct intervention implications, and response patterns vary substantially across conditioning levels.

To bridge this gap, this paper develops causal inference for conditional average effects in three-level full designs via potential outcomes. The main contributions of this work are summarized as follows:
\begin{enumerate}[(i)]
    \item Using potential outcomes, we propose the definitions of conditional average main effects (CAMEs) and conditional average interaction effects (CAIEs) for three-level full designs, and construct unified contrast representations for general three-level designs via Kronecker products and permutation matrices.
    \item Under equal-replication complete randomization, we derive unbiased linear contrast estimators, establish exact variance decompositions and expectation-conservative Neymanian variance estimators, and prove the asymptotic normality of the estimators and standardized statistics.
    \item Numerical simulations across various effect structures, correlation levels, and numbers of factors verify the finite-sample performance of the proposed method, while 
	two real experimental datasets demonstrate its ability to uncover conditional sign reversals, intermediate-level extrema, and interaction heterogeneity missed by traditional analysis of variance and two-level designs.
\end{enumerate}

The remainder of this paper is organized as follows. Section~\ref{sec2} defines CAMEs and CAIEs for single-factor, two-factor, and general \(3^K\) full designs via contrast matrices. Section~\ref{sec3} develops randomization-based causal estimators, conservative variance estimation, and asymptotic inference under equal-replication complete randomization. Section~\ref{sec4} conducts numerical simulations, Section~\ref{sec5} illustrates the methodology through two real experimental datasets, and Section~\ref{sec:conclusions and discussion} concludes with future research directions.

\section{Conditional average main and interaction effects} \label{sec2} 

{ Consider a $3^K$ full design with  \(K\) factors $1, \ldots, K$, each with three levels \(0, 1, 2\), where \(0\) denotes a baseline level, and  $1$ and $2$ represent two treatment levels.  For different factors $k_1, \ldots, k_l\in \{1,\ldots, K\}(l\geq 2)$,  $k_1k_2\cdots k_l$ is called the $l$-order factor interaction of factors $k_1, \ldots, k_l$.  In particular, $l = 2$ corresponds to a two-factor interaction. According to the effect hierarchy principle \citep{wu2009experiments}, lower-order effects are more likely to be important than higher-order ones, and effects of the same order are equally likely to be important. Thus, we only focus on the main effect and two-factor interaction effects of the three-level designs via potential outcomes. { In the work, the main effect and two-factor interaction effects are also called low-order effects, compared with the effects of the third order or above.} For the sake of intuition, we take three-level designs with a single factor and two factors as examples to introduce the concept of main and interaction effects, and then extend to those of $3^K(K\geq 2)$ designs.  }

In a randomized experiment, suppose there is only one treatment factor $A$ with levels 0, 1, and 2 in $N$ units.  For the $i$th $(i=1,\ldots, N)$ unit, let$Y_i(z)$ is the potential outcomes of  the $z$th $(z=0,1,2)$ level of the factor $A$. Thus, for each unit $i$, the outcome of interest has three versions $Y_i(0), Y_i(1)$ and $Y_i(2)$. Suppose that potential outcomes $Y_i(z)(z=0,1,2, i=1,\ldots, N)$ satisfy the stable unit treatment value assumption (SUTVA) \citep{dasgupta2015causal}: (i) for the $i$th unit, the potential outcome $Y_i(z)$ of level $z$ depends only on the treatment level or combination it is assigned, and not on the assignments of the other units, and  (ii) given a level $z$ and unit $i$, there exists exactly one potential outcome $Y_i(z)$. Under the SUTVA, we call $\tau_{i}(z)=Y_i(z)-Y_i(0)(z=1,2, i=1,\ldots,N)$  the individual causal effects of the $z$th $(z=1,2)$ level relative to level 0 in the $i$th unit. However, it is difficult to infer the individual causal effects $\tau_{i}(z)$ since we observe only one of $Y_i(0), Y_i(1)$ and $Y_i(2)$ in the $i$th unit. To solve the problem, define the average effect of the level  $z (z=1,2)$ of the factor $A$ as follows
\begin{align}\label{avetauz}
\tau_A(z)=\frac{1}{N}\sum_{i=1}^N(Y_i(z)-Y_i(0))\triangleq\bar{Y}(z)-\bar{Y}(0), \ \ z=1,2,
\end{align}
where $\bar{Y}(z)=\frac{1}{N}\sum_{i=1}^NY_i(z)$. Denote $\boldsymbol{\tau}_A=(\tau_A(1), \tau_A(2))^T$ and $\bar{\mathbf Y}=(\bar Y(0), \bar Y(1),  \bar Y(2))^T$, where $T$ denotes the transpose of a matrix or vector.  Let ${\bf 1}_l$ be a column vector with $l$ elements of 1, and ${\bf I}_l$ be an $l$-order identity matrix. In matrix form, combined with $\tau_A(z)$,   the  average effect of the factor $A$ is defined by
\begin{equation} \label{avetau}
	\boldsymbol\tau_A
	=
	\begin{pmatrix} 
		\tau_A(1)\\ 
		\tau_A(2) 
	\end{pmatrix} 
	=
	\begin{pmatrix} 
		\bar Y(1)-\bar Y(0)\\ 
		\bar Y(2)-\bar Y(0) 
	\end{pmatrix} 
	=
	\begin{pmatrix} 
		-1 & 1 & 0\\ 
		-1 & 0 & 1
	\end{pmatrix} 
	\bar{\mathbf Y} 
	\triangleq
	{L}_{1}\bar{\mathbf Y}, 
\end{equation} 
where \({L}_{1}=(-\mathbf{1}_2, I_2)\) is a contrast matrix to measure the magnitude of change in a level relative to the baseline.
 
In a \(3^2\) design with factors $A$ and $B$, there are totally 9 treatment combinations \((z_1,z_2)\) for \(z_1,z_2 \in \{0,1,2\}\). Let \(Y_i(z_1,z_2)\) be the potential outcome of the treatment combination  \((z_1,z_2)\) for unit \(i\). Define the average potential outcome \(\bar{Y}(z_1,z_2)=\frac{1}{N}\sum_{i=1}^NY_i(z_1,z_2)\), and an average potential outcome vector $\bar{\mathbf Y} = \bigl(\bar Y(0,0),\ \bar Y(1,0),\ \bar Y(2,0),\ldots,\ \bar Y(2,2)\bigr)^T.$
Denote $\bar{\mathbf{Y}}(z_2) = \bigl(\bar{Y}(0,z_2), \bar{Y}(1,z_2), \bar{Y}(2,z_2)\bigr)^T.$
The conditional average main effect (CAME) of level $z_1$ for factor \(A\) at a fixed level \(z_2\) of factor \(B\) is defined by
\begin{align*}
\tau_A(z_1\mid z_2) &=\bar{Y}(z_1,z_2)-\bar{Y}(0,z_2), \ \ z_1\in  \{1,2\}.
\end{align*}
Thus,   the CAME vector of  factor $A$ for a fixed \(z_2\) of factor $B$ is
\begin{align}\label{tauAz}
	\boldsymbol\tau_{A \mid z_{2}}
	&=
	\begin{pmatrix}
		\tau_A(1\mid z_{2})\\
		\tau_A(2\mid z_{2})
	\end{pmatrix}
	=
	\begin{pmatrix}
		\bar Y(1,z_{2})-\bar Y(0,z_{2})\\
		\bar Y(2,z_{2})-\bar Y(0,z_{2})
	\end{pmatrix}
	=
	\begin{pmatrix} 
		-1 & 1 & 0\\ 
		-1 & 0 & 1
	\end{pmatrix} 
	\bar{\mathbf Y}( z_2)
	\triangleq
	{L}_{1}\bar{\mathbf Y}(z_2),\quad z_2=0,1,2.
\end{align}
We combine the CAME  vectors \(\boldsymbol\tau_{A \mid 0}\), \(\boldsymbol\tau_{A \mid 1}\), and \(\boldsymbol\tau_{A \mid 2}\), and obtain a 6-dimensional vector
$$ 
\boldsymbol\tau_{A\mid B} = 
(\boldsymbol\tau_{A \mid 0}, \boldsymbol\tau_{A \mid 1}, \boldsymbol\tau_{A \mid 2})^T
= (I_3 \otimes {L}_{1})\bar{\mathbf{Y}},
$$
which reflect  the global CAME of factor \(A\) across all levels of \(z_2\) for factor $B$.

Denote $\bar{\mathbf{Y}}(z_1) = \bigl(\bar{Y}(z_1,0), \bar{Y}(z_1,1),\bar{Y}(z_1,2)\bigr)^T.$ {  Similarly, the CAME  for level $z_2$ of factor \(B\) at a fixed level \(z_1\) of factor \(A\) is
$\tau_B(z_2\mid z_1) =\bar{Y}(z_1,z_2)-\bar{Y}(z_1,0)$ for $z_2\in  \{1,2\}.$
The CAME  vectors of factor $B$ for a fixed \(z_1\) is 
$\boldsymbol\tau_{B \mid z_{1}}={L}_{1}\bar{\mathbf{Y}}(z_1).$  Combined with $\boldsymbol\tau_{B \mid z_{1}}(z_1=0,1,2)$, we introduce a permutation matrix 
$$
\mathbf{P}_B = \begin{pmatrix}
	1&0&0&0&0&0&0&0&0\\
	0&0&0&1&0&0&0&0&0\\
	0&0&0&0&0&0&1&0&0\\
	0&1&0&0&0&0&0&0&0\\
	0&0&0&0&1&0&0&0&0\\
	0&0&0&0&0&0&0&1&0\\
	0&0&1&0&0&0&0&0&0\\
	0&0&0&0&0&1&0&0&0\\
	0&0&0&0&0&0&0&0&1
\end{pmatrix}.
$$
so that the global CAME vector is expressed as
$\boldsymbol\tau_{B\mid A} = (\boldsymbol\tau_{B \mid 0},
	\boldsymbol\tau_{B \mid 1},
	\boldsymbol\tau_{B \mid 2})^T
= (I_3 \otimes {L}_{1}) \mathbf{P}_B \bar{\mathbf{Y}}$. }

Note that the distinction between two-factor and single-factor designs lies in interaction effects, which characterize how much the conditional effect of one factor changes as the level of the other factor varies.
In the two-factor design, define a difference of two CAMEs
\begin{align*}
\tau_{AB}(z_1,z_2)
=
\tau_A(z_1\mid z_2)-\tau_A(z_1\mid 0)
=
\bar{Y}(z_1,z_2)-\bar{Y}(0,z_2)-\bar{Y}(z_1,0)+\bar{Y}(0,0),
\ \ z_1, z_2\in\{1,2\}.
\end{align*}
Thus, the average interaction effect of $AB$ is expressed by
\begin{align}\label{AB}
\boldsymbol\tau_{AB}
=
\begin{pmatrix}
	\tau_{AB}(1,1)\\
	\tau_{AB}(1,2)\\
	\tau_{AB}(2,1)\\
	\tau_{AB}(2,2)
\end{pmatrix}
=
\begin{pmatrix}
	1 & -1 & 0 & -1 & 1 & 0 & 0 & 0 & 0\\
	1 & -1 & 0 & 0 & 0 & 0 & -1 & 1 & 0\\
	1 & 0 & -1 & -1 & 0 & 1 & 0 & 0 & 0\\
	1 & 0 & -1 & 0 & 0 & 0 & -1 & 0 & 1
\end{pmatrix}
\bar{\mathbf Y}\triangleq {L}_{12}\bar{\mathbf{Y}}.
\end{align}


Next, we extend the definitions of effects to \(3^K\) designs with \(K\ge 2\). {  Denote   \(Q=3^K\). A \(3^K\) design contains \(Q\)} treatment combinations \(\mathbf z_m=(z_1,\dots,z_K)\) with \(z_k\in\{0,1,2\}\) for \(k=1,\dots,K, m=1,\ldots, Q\).  Let \(Y_i(\mathbf z_m)\) be the potential outcome of the $m$th treatment combination \(\mathbf z_m\) in unit \(i\), satisfying the SUTVA assumption. Define the average potential outcome \(\bar Y(\mathbf z_m)=\frac{1}{N}\sum_{i=1}^N Y_i(\mathbf z_m)\), and let \(\mathbf z_{\overline k}=(z_1,\dots,z_{k-1},z_{k+1},\dots,z_K)\) be the level combinations of all factors except that of the factor \(k\). Denote $\overline{k}=\{1,\ldots, K\}\setminus \{k\}$ and $\overline{jk}=\{1,\ldots, K\}\setminus \{j, k\}$. For a fixed level combination \(\mathbf z_{\overline k}\), let \(\bar Y( z_{k},  \mathbf z_{\overline k})\) denote the average potential outcome of the combination in which factor \(k\) is set to level \(z_k\), with the remaining factors fixed at \(\mathbf z_{\overline k}\).
Denote a local potential outcome vector
$\bar{\mathbf Y}(\mathbf z_{\overline k})
=\bigl(\bar Y(0,\mathbf z_{\overline k}),\bar Y(1,\mathbf z_{\overline k}),\bar Y(2,\mathbf z_{\overline k})\bigr)^\top .$

\begin{definition}\label{def1}{\rm 
For given \(\mathbf z_{\overline k}\)  of other factors $j(j\neq k)$ and  $z_k\in\{1,2\}$,  $\tau_k(z_k\mid\mathbf z_{\overline k})=\bar Y(z_k,\mathbf z_{\overline k})-\bar Y(0,\mathbf z_{\overline k})$  is called the CAME  of level $z_k$ for the factor \(k\) relative to the baseline \(0\).  The CAME vector of factor \(k\) is defined by}
\begin{align}\label{taukz}
\boldsymbol\tau_{k\mid\mathbf z_{\overline k}}
=
\begin{pmatrix}
\tau_k(1\mid\mathbf z_{\overline k})\\
\tau_k(2\mid\mathbf z_{\overline k})
\end{pmatrix}
=
\begin{pmatrix}
-1&1&0\\
-1&0&1
\end{pmatrix}
\bar{\mathbf Y}(\mathbf z_{\overline k})
\triangleq
{L}_{1}\bar{\mathbf Y}(\mathbf z_{\overline k}). 
\end{align}
\end{definition}

By Definition \ref{def1}, for all \(\mathbf z_{\overline k}\) , we have a global   CAME  of factor $k$ as follows
\begin{align}\label{tauk}
\boldsymbol\tau_{k\mid \overline k}=
(\boldsymbol\tau_{k\mid\mathbf z_{\overline k}=(0,\dots,0)}, \ldots, 
\boldsymbol\tau_{k\mid\mathbf z_{\overline k}=(2,\dots,2)})^T \triangleq 
(\boldsymbol\tau_{k\mid(0,\dots,0)}, \ldots, \boldsymbol\tau_{k\mid(2,\dots,2)})^T.
\end{align}
Denote \(\bar{\mathbf Y}=(\bar Y(\mathbf z_1),\dots,\bar Y(\mathbf z_Q))^T\), where the treatment combinations are ordered lexicographically. 
 Let \(\mathbf L_k=(I_{3^{K-1}}\otimes {L}_{1})\mathbf{P}_k\) be the contrast matrix for factor \(k\), where the permutation matrix \(\mathbf{P}_k\) reorders \(\bar{\mathbf Y}\) so that the levels of factor \(k\) form contiguous blocks.
For example, take \(K=2\), \(k=2\), and $P_2=P_B$, we have 
$\boldsymbol\tau_{2\mid \overline 2}=(I_3\otimes {L}_{1})\mathbf{P}_2\bar{\mathbf Y}.$

Consider two factors \(j\) and \(k\) of the \(3^K\) design for \(j<k\). Let \(\mathbf z_{\overline{jk}}=(z_1,\dots, z_{j-1}, z_{j+1}, \ldots, z_{k-1},z_{k+1},\dots,z_K)\) be the level combinations of all factors except factors \(j\) and \(k\). Similarly, for a fixed level combination \(\mathbf z_{\overline{jk}}\), let \(\bar Y(z_j, z_k, \mathbf z_{\overline{jk}})\) denote the average potential outcome in which factors \(j\) and \(k\) are set to levels \(z_j\) and \(z_k\) respectively, with the remaining factors fixed at \(\mathbf z_{\overline{jk}}\).
Denote a local potential outcome vector
\begin{align*}
\bar{\mathbf Y}(\mathbf z_{\overline{jk}})
=&
\bigl(
\bar Y(0,0,\mathbf z_{\overline{jk}}),
\bar Y(1,0,\mathbf z_{\overline{jk}}),
\bar Y(2,0,\mathbf z_{\overline{jk}}),
\bar Y(0,1,\mathbf z_{\overline{jk}}),
\bar Y(1,1,\mathbf z_{\overline{jk}}),\\
&\bar Y(2,1,\mathbf z_{\overline{jk}}),
\bar Y(0,2,\mathbf z_{\overline{jk}}),
\bar Y(1,2,\mathbf z_{\overline{jk}}),
\bar Y(2,2,\mathbf z_{\overline{jk}})
\bigr)^\top.
\end{align*}


\begin{definition}\label{def2}{\rm  
For a given \(\mathbf z_{\overline{jk}}\) of other factors $l$ with $l\neq j, k$ and $j<k$,  define the difference in the conditional main effect of level $z_j$ for factor \(j\) when factor \(k\) changes from the baseline \(0_k\) to level \(z_k\)
\begin{align*}
\tau_{jk}(z_j,z_k\mid\mathbf z_{\overline{jk}})
=&\tau_j(z_j\mid z_k,\mathbf z_{\overline{jk}})-
\tau_j(z_j\mid 0_k,\mathbf z_{\overline{jk}})
\\
=&
\bar Y(z_j,z_k,\mathbf z_{\overline{jk}})
-\bar Y(0_j,z_k,\mathbf z_{\overline{jk}})
-\bar Y(z_j,0_k,\mathbf z_{\overline{jk}})
+\bar Y(0_j,0_k,\mathbf z_{\overline{jk}}), \;  z_j,z_k\in\{1,2\},
\end{align*}
called the conditional average interaction effect (CAIE) of factors \(j\) and \(k\). The CAIE vector of the factors \(j\) and \(k\) is defined by}
\begin{align}\label{taujk}
\boldsymbol\tau_{jk\mid\mathbf z_{\overline{jk}}}
=
\begin{pmatrix}
\tau_{jk}(1,1\mid\mathbf z_{\overline{jk}})\\
\tau_{jk}(1,2\mid\mathbf z_{\overline{jk}})\\
\tau_{jk}(2,1\mid\mathbf z_{\overline{jk}})\\
\tau_{jk}(2,2\mid\mathbf z_{\overline{jk}})
\end{pmatrix}
=
\begin{pmatrix}
1&-1&0&-1&1&0&0&0&0\\
1&-1&0&0&0&0&-1&1&0\\
1&0&-1&-1&0&1&0&0&0\\
1&0&-1&0&0&0&-1&0&1
\end{pmatrix}
\bar{\mathbf Y}(\mathbf z_{\overline{jk}})
\triangleq
 L_{12}\bar{\mathbf Y}(\mathbf z_{\overline{jk}}).
\end{align}
\end{definition}

\begin{remark}{\rm
By the symmetry of differences in Definition~\ref{def2}, the CAIE does not depend on which factor's conditional main effect is differenced. Specifically, for any two distinct factors $j$ and $k$ with $j > k$, define $\tau_{jk}(z_j,z_k\mid\mathbf{z}_{\overline{jk}})$ as the difference in the conditional main effect of level $z_k$ for factor $k$ when factor $j$ changes from $0_j$ to $z_j$ yields
\[
\tau_{jk}(z_j,z_k\mid\mathbf{z}_{\overline{jk}})
= \tau_k(z_k\mid z_j,\mathbf{z}_{\overline{jk}}) - \tau_k(z_k\mid 0_j,\mathbf{z}_{\overline{jk}})
= \tau_j(z_j\mid z_k,\mathbf{z}_{\overline{jk}}) - \tau_j(z_j\mid 0_k,\mathbf{z}_{\overline{jk}})
= \tau_{kj}(z_k,z_j\mid\mathbf{z}_{\overline{jk}})
\]
for $z_j,z_k\in\{1,2\}$. Consequently, the CAIE vector $\boldsymbol{\tau}_{jk\mid\mathbf{z}_{\overline{jk}}}$ contains the exact same four scalar components as $\boldsymbol{\tau}_{kj\mid\mathbf{z}_{\overline{jk}}}$, differing only by swapping the $\tau_{jk}(1,2\mid\mathbf z_{\overline{jk}})$ and $\tau_{jk}(2,1\mid\mathbf z_{\overline{jk}})$ entries. Therefore, we restrict attention to ordered factor pairs $j < k$ without loss of generality in the remainder of the paper.}
\end{remark}

By Definition \ref{def2}, for all \(\mathbf z_{\overline{jk}}\), we have a global CAIE of factors \(j\) and \(k\) as follows
\begin{align}\label{gtaujk}
\boldsymbol\tau_{jk\mid \overline{jk}}=
(\boldsymbol\tau_{jk\mid\mathbf z_{\overline{jk}}=(0,\dots,0)}, \ldots, 
\boldsymbol\tau_{jk\mid\mathbf z_{\overline{jk}}=(2,\dots,2)})^T \triangleq 
(\boldsymbol\tau_{jk\mid(0,\dots,0)}, \ldots, \boldsymbol\tau_{jk\mid(2,\dots,2)})^T.
\end{align}
Because factors \(j\) and \(k\) are generally non-adjacent in \(\bar{\mathbf Y}\), we introduce a permutation matrix \(\mathbf{P}_{jk}\) that reorders \(\bar{\mathbf Y}\) so that the levels of factors \(j\) and \(k\) form contiguous blocks, aligning with the target ordering of \(\boldsymbol\tau_{jk}\). Let \(\mathbf L_{jk}=(I_{3^{K-2}}\otimes L_{12})\mathbf{P}_{jk}\) be the contrast matrix for the pair \((j,k)\). Then, Equation (\ref{gtaujk}) is simplified as
$\boldsymbol\tau_{jk\mid \overline{jk}}=\mathbf L_{jk}\bar{\mathbf Y}.$
For example, take \(K=2\), then \(\mathbf{P}_{12}=I_9\), and
\(\boldsymbol\tau_{12}=\mathbf L_{12}\bar{\mathbf Y}.\)

\begin{example}
\label{ex3} \rm 
Consider a \(3^3\) design with factors labeled \(1,2,3\). The CAMEs of  factors \(1, 2,\) and \(3\) are
$$\boldsymbol\tau_{1\mid (z_2,z_3)}= {L}_{1}\bar{\mathbf Y}(z_2,z_3),  \ \
 \boldsymbol\tau_{2\mid (z_1,z_3)}= {L}_{1}\bar{\mathbf Y}(z_1,z_3),   \ \ 
 \boldsymbol\tau_{3\mid (z_1,z_2)}= {L}_{1}\bar{\mathbf Y}(z_1,z_2),$$
where \({L}_{1}\) is the single-factor contrast matrix. The global main-effect vectors are
\begin{align*}
\boldsymbol\tau_{1\mid 23}=\mathbf L_1\bar{\mathbf Y}
=&
(\boldsymbol\tau_{1\mid(0,0)},\ \ldots,\ \boldsymbol\tau_{1\mid(2,2)})^T,\\ 
 \boldsymbol\tau_{2\mid 13}=\mathbf L_2\bar{\mathbf Y}
=&
(\boldsymbol\tau_{2\mid(0,0)},\ \ldots,\ \boldsymbol\tau_{2\mid(2,2)})^T,\\ 
\boldsymbol\tau_{3\mid 12}=\mathbf L_3\bar{\mathbf Y}
=&
(\boldsymbol\tau_{3\mid(0,0)},\ \ldots,\ \boldsymbol\tau_{3\mid(2,2)})^T,
\end{align*}
with
\(\mathbf L_1=I_9\otimes {L}_{1}\), $\mathbf L_2=(I_9\otimes {L}_{1})\mathbf{P}_2$, and \(\mathbf L_3=(I_9\otimes {L}_{1})\mathbf{P}_3\). For the  interactions \(12, 13,\) and \(23\), the CAIEs are
$\boldsymbol\tau_{12\mid z_3}
=L_{12}\bar{\mathbf Y}(z_3),$
$\boldsymbol\tau_{13\mid z_2}
= L_{12}\bar{\mathbf Y}(z_2),$ and 
${ \boldsymbol\tau_{23\mid z_1}=L_{12}\bar{\mathbf Y}(z_1),}$
where \(L_{12}\) is the two-factor contrast matrix. The global interaction vectors are
\begin{align*}
\boldsymbol\tau_{12\mid 3}=&\mathbf L_{12}\bar{\mathbf Y}
\triangleq
(\boldsymbol\tau_{12\mid 0},\ \boldsymbol\tau_{12\mid 1},\ \boldsymbol\tau_{12\mid 2})^T,
\\
\boldsymbol\tau_{13\mid 2}=&\mathbf L_{13}\bar{\mathbf Y}
\triangleq
(\boldsymbol\tau_{13\mid 0},\ \boldsymbol\tau_{13\mid 1},\ \boldsymbol\tau_{13\mid 2})^T, \\ \boldsymbol\tau_{23\mid 1}=&\mathbf L_{23}\bar{\mathbf Y}
\triangleq
(\boldsymbol\tau_{23\mid 0},\ \boldsymbol\tau_{23\mid 1},\ \boldsymbol\tau_{23\mid 2})^T,
\end{align*}
with
\(\mathbf L_{12}=I_3\otimes L_{12}\), \(\mathbf L_{13}=(I_3\otimes L_{12})\mathbf{P}_{13}\) and $\mathbf L_{23}= (I_3\otimes L_{12})\mathbf{P}_{23}  $.
\end{example}

\section{  Causal estimation under random assignment mechanism}\label{sec3} 

Consider any $3^K$ design with $Q$ treatment combinations $\{\mathbf{z}_1, \dots,  \mathbf{z}_Q\}$. Under the SUTVA, let $W_i(\mathbf{z}_m) \in \{0, 1\}$ be the random assignment indicator for unit $i$ receiving combination $\mathbf{z}_m$. Under equal-replication complete randomization, each unit receives exactly one combination, and each combination receives $r$ units ($N = Qr$), so that $\sum_{m=1}^{Q} W_i(\mathbf{z}_m) = 1$ for all $i$, $\sum_{i=1}^{N} W_i(\mathbf{z}_m) = r$ for all $m$, and $\mathbb{E}[W_i(\mathbf{z}_m) \mid \mathbf{Y}] = 1/Q = r/N$. The observed outcome of unit $i$ and the sample mean for combination $\mathbf{z}_m$ are respectively defined by
\begin{equation}\label{Yobs}
Y_i^{\mathrm{obs}} = \sum_{m=1}^{Q} W_i(\mathbf{z}_m) Y_i(\mathbf{z}_m),
\ \
\bar{Y}^{\mathrm{obs}}(\mathbf{z}_m) = \frac{1}{r}\sum_{i=1}^{N} W_i(\mathbf{z}_m) Y_i^{\mathrm{obs}} = \frac{1}{r}\sum_{i=1}^{N} W_i(\mathbf{z}_m) Y_i(\mathbf{z}_m).
\end{equation}
Denote the observed sample mean vector by $\bar{\mathbf{Y}}^{\mathrm{obs}} = (\bar{Y}^{\mathrm{obs}}(\mathbf{z}_1), \dots, \bar{Y}^{\mathrm{obs}}(\mathbf{z}_Q))^{T}$. Define a finite-population covariance of potential outcomes under combinations $\mathbf{z}_m$ and $\mathbf{z}_{m'}$ as
\[
S_{mm'} = \frac{1}{N - 1}\sum_{i=1}^{N}\bigl[Y_i(\mathbf{z}_m) - \bar{Y}(\mathbf{z}_m)\bigr]\bigl[Y_i(\mathbf{z}_{m'}) - \bar{Y}(\mathbf{z}_{m'})\bigr],
\]
yielding the $Q \times Q$ covariance matrix $S = (S_{mm'})_{Q \times Q}$. The unbiasedness and exact covariance structure of $\bar{\mathbf{Y}}^{\mathrm{obs}}$ are obtained below.

\begin{lemma}
\label{lem1} \rm 
Under equal-replication complete randomization, the observed sample mean vector $\bar{\mathbf{Y}}^{\mathrm{obs}}$ is unbiased for the finite-population potential-outcome mean vector $\bar{\mathbf{Y}}$, that is,
$\mathbb{E}\bigl[\bar{\mathbf{Y}}^{\mathrm{obs}} \mid \mathbf{Y}\bigr] = \bar{\mathbf{Y}}.$
\end{lemma}

\begin{proof}
Because all potential outcomes $\mathbf{Y}$ are fixed, for any treatment combination $\mathbf{z}_m$ ($m = 1, \dots, Q$), by (\ref{Yobs}), linearity of expectation yields
\begin{align*}
\mathbb{E}\bigl[\bar{Y}^{\mathrm{obs}}(\mathbf{z}_m) \mid \mathbf{Y}\bigr]
&= \frac{1}{r}\sum_{i=1}^N \mathbb{E}\bigl[W_i(\mathbf{z}_m) \mid \mathbf{Y}\bigr] Y_i(\mathbf{z}_m)
= \frac{1}{r}\sum_{i=1}^N \frac{r}{N} Y_i(\mathbf{z}_m)
= \frac{1}{N}\sum_{i=1}^N Y_i(\mathbf{z}_m)
= \bar{Y}(\mathbf{z}_m).
\end{align*}
Stacking the $Q$ components into vector form immediately gives $\mathbb{E}[\bar{\mathbf{Y}}^{\mathrm{obs}} \mid \mathbf{Y}] = \bar{\mathbf{Y}}$.  
\end{proof}

\begin{lemma} \label{lem2} \rm 
Under equal-replication complete randomization, the covariance matrix of $\bar{\mathbf{Y}}^{\mathrm{obs}}$ has an exact decomposition 
$$
\operatorname{Var}\bigl(\bar{\mathbf{Y}}^{\mathrm{obs}} \mid \mathbf{Y}\bigr)
= \frac{1}{r}\operatorname{diag}(S) - \frac{1}{N}S,
$$
where $\operatorname{diag}(S) = \operatorname{diag}(S_{11}, \dots, S_{QQ})$.
\end{lemma}

\begin{proof}
For any two treatment combinations $\mathbf{z}_m$ and $\mathbf{z}_{m'}$, we have
\[
\operatorname{Cov}\bigl(\bar{Y}^{\mathrm{obs}}(\mathbf{z}_m), \bar{Y}^{\mathrm{obs}}(\mathbf{z}_{m'}) \mid \mathbf{Y}\bigr)
= \frac{1}{r^2}\sum_{i=1}^N\sum_{j=1}^N \operatorname{Cov}\bigl(W_i(\mathbf{z}_m), W_j(\mathbf{z}_{m'}) \mid \mathbf{Y}\bigr) Y_i(\mathbf{z}_m) Y_j(\mathbf{z}_{m'}).
\]
Under complete randomization, the covariance of the assignment indicators satisfies
\begin{equation*}
\operatorname{Cov}\bigl(W_i(\mathbf{z}_m), W_j(\mathbf{z}_{m'}) \mid \mathbf{Y}\bigr) =
\begin{cases}
\dfrac{r(N-r)}{N^2}, & i = j,\; m = m',\\[6pt]
-\dfrac{r(N-r)}{N^2(N-1)}, & i \neq j,\; m = m',\\[6pt]
-\dfrac{r^2}{N^2}, & i = j,\; m \neq m',\\[6pt]
\dfrac{r^2}{N^2(N-1)}, & i \neq j,\; m \neq m'.
\end{cases}
\end{equation*}

For $m = m'$, splitting the double sum into $i = j$ and $i \neq j$, and using the identity $\sum_{i \neq j} Y_i(\mathbf{z}_m)Y_j(\mathbf{z}_m) = N^2\bar{Y}^2(\mathbf{z}_m) - \sum_{i=1}^N Y_i^2(\mathbf{z}_m)$, we obtain
\begin{align*}
\operatorname{Var}\bigl(\bar{Y}^{\mathrm{obs}}(\mathbf{z}_m) \mid \mathbf{Y}\bigr)
&= \left(\frac{1}{r} - \frac{1}{N}\right)\frac{1}{N - 1}\sum_{i=1}^N \bigl(Y_i(\mathbf{z}_m) - \bar{Y}(\mathbf{z}_m)\bigr)^2
= \left(\frac{1}{r} - \frac{1}{N}\right) S_{mm}.
\end{align*}

For $m \neq m'$, applying the identity $\sum_{i \neq j} Y_i(\mathbf{z}_m)Y_j(\mathbf{z}_{m'}) = N^2\bar{Y}(\mathbf{z}_m)\bar{Y}(\mathbf{z}_{m'}) - \sum_{i=1}^N Y_i(\mathbf{z}_m)Y_i(\mathbf{z}_{m'})$ yields that
\begin{align*}
\operatorname{Cov}\bigl(\bar{Y}^{\mathrm{obs}}(\mathbf{z}_m), \bar{Y}^{\mathrm{obs}}(\mathbf{z}_{m'}) \mid \mathbf{Y}\bigr)
&= -\frac{1}{N(N - 1)}\sum_{i=1}^N \bigl(Y_i(\mathbf{z}_m) - \bar{Y}(\mathbf{z}_m)\bigr)\bigl(Y_i(\mathbf{z}_{m'}) - \bar{Y}(\mathbf{z}_{m'})\bigr)
= -\frac{S_{mm'}}{N}.
\end{align*}

Combining the diagonal and off-diagonal entries into matrix form gives
$\operatorname{Var}\bigl(\bar{\mathbf{Y}}^{\mathrm{obs}} \mid \mathbf{Y}\bigr)
= \frac{1}{r}\operatorname{diag}(S) - \frac{1}{N}S.$
\end{proof}

 In Lemma \ref{lem2}, $\frac{1}{r}\operatorname{diag}(S)$ corresponds to the marginal sampling variance across individual cells, whereas  $-\frac{1}{N}S$ arises from sampling without replacement across a finite population and captures the cross-combination covariance structure of potential outcomes.

Although the definitions of causal effects for single-factor designs, two-factor designs, and \(3^K (K \ge 3)\) designs in Section \ref{sec2} are slightly different, they can all be estimated, using Lemma \ref{lem1} and Lemma \ref{lem2}, to derive the specific estimators and variance matrices for the average effect (\ref{avetau}) of a single factor \(A\), the CAME vector (\ref{tauAz}) and the average interaction effect (\ref{AB}) of two-factor designs, and then the CAME (\ref{taukz}) and CAIE (\ref{taujk}) of \(3^K (K \ge 3)\) designs.  

For a single-factor design, under the SUTVA, the observed outcome of unit $i$, denoted by $Y_i^{\mathrm{obs}}$, only depends on the level of factor $A$ assigned. Let \(W_i(z)\) be a random assignment indicator for unit \(i\) receiving level \(z \in \{0,1,2\}\):
\begin{align*}
W_i(z)=\left\{\begin{array}{ll}
1, & \mbox{if unit } i \mbox{ is assigned to level } z \mbox{ of factor } A,\\
0, & \mbox{otherwise.}
\end{array}\right.
\end{align*}
Under equal-replication complete randomization, each level $z$ receives \(r\) units and \(N=3r\). Thus, \(\mathbb{E}[W_i(z)] = 1/3\). Since each unit receives exactly one level, \(\sum_{z=0}^2 W_i(z)=1\) and \(\sum_{i=1}^N W_i(z)=r\). Thus,  the observed outcome of unit $i(i=1,\ldots, N)$ is defined by $Y_i^{\mathrm{obs}} = \sum_{z=0}^2 W_i(z)Y_i(z)$ for $z=0,1,2$. Denote the sample mean for level \(z\) by
\begin{equation*}
	\bar Y^{\mathrm{obs}}(z) =\frac{1}{r}\sum_{i: W_i(z)=1}Y_i^{\mathrm{obs}}= \frac{1}{r}\sum_{i=1}^N W_i(z)Y_i(z).
\end{equation*}
Denote \(\bar{\mathbf Y}^{\mathrm{obs}} = (\bar Y^{\mathrm{obs}}(0), \bar Y^{\mathrm{obs}}(1), \bar Y^{\mathrm{obs}}(2))^T\). The estimator $\hat{\boldsymbol\tau}_A$ of the average effect ${\boldsymbol\tau}_A$ in  (\ref{avetau})  is expressed by
\begin{align}\label{hattauA}
\hat{\boldsymbol\tau}_A = {L}_1\bar{\mathbf Y}^{\mathrm{obs}} = 
\begin{pmatrix}
\bar Y^{\mathrm{obs}}(1) - \bar Y^{\mathrm{obs}}(0) \\ 
\bar Y^{\mathrm{obs}}(2) - \bar Y^{\mathrm{obs}}(0)
\end{pmatrix}. 
\end{align}

\begin{theorem}\label{thm1}\rm
For a single-factor design, we have  \(\mathbb{E}[\hat{\boldsymbol\tau}_A \mid \mathbf{Y}] = \boldsymbol\tau_A\), and 
\begin{align*}
\operatorname{Var}(\hat{\boldsymbol\tau}_A \mid \mathbf{Y})
= \frac{1}{r}\begin{pmatrix}
	S_{00} + S_{11} & S_{00}\\
	S_{00} & S_{00} + S_{22}
\end{pmatrix}
- \frac{1}{N}\begin{pmatrix}
	S_{00} - 2S_{01} + S_{11} & S_{00} - S_{01} - S_{02} + S_{12}\\
	S_{00} - S_{01} - S_{02} + S_{12} & S_{00} - 2S_{02} + S_{22}
\end{pmatrix}.
\end{align*} 
\end{theorem}
\begin{proof} By Lemma \ref{lem1}, this linear contrast estimator $\hat{\boldsymbol\tau}_A $ of  $\boldsymbol\tau_A$ is unbiased, i.e., \(\mathbb{E}[\hat{\boldsymbol\tau}_A \mid \mathbf{Y}] = \boldsymbol\tau_A\). To evaluate variability, define a finite population covariance between different levels \(z\) and \(z'\) of the factor \(A\) as
\[
	S_{zz'} = \frac{1}{N-1}\sum_{i=1}^N \bigl[Y_i(z) - \bar{Y}(z)\bigr]\bigl[Y_i(z') - \bar{Y}(z')\bigr], \ \  z, z'=0,1,2,
\]
yielding a \(3\times 3\) covariance matrix \(S = (S_{zz'})_{3\times 3}\). By Lemma \ref{lem2}, the variance matrix of \(\hat{\boldsymbol\tau}_A\) is
\begin{align*}
\operatorname{Var}(\hat{\boldsymbol\tau}_A \mid \mathbf{Y})
= \frac{1}{r}{L}_1\operatorname{diag}(S){L}_1^T - \frac{1}{N}{L}_1 S {L}_1^T.
\end{align*} 
\end{proof}

For a two-factor design with factors \(A\) and \(B\), let \(W_i(z_1, z_2) \in \{0,1\}\) be an assignment indicator for unit \(i\) receiving the treatment combination \((z_1, z_2) \in \{0,1,2\}^2\), with \(\sum_{z_1,z_2} W_i(z_1,z_2)=1\) and \(\sum_{i=1}^N W_i(z_1,z_2)=r\). The observed outcome and sample mean are denoted by
\begin{equation}
	\label{eq:obs_mean_two}
	Y_i^{\mathrm{obs}} = \sum_{z_1,z_2} W_i(z_1, z_2)Y_i(z_1, z_2),
	\ \ 
	\bar Y^{\mathrm{obs}}(z_1, z_2) = \frac{1}{r}\sum_{i=1}^N W_i(z_1, z_2)Y_i(z_1, z_2), \ \ z_1,z_2\in \{0,1,2\}.
\end{equation}
Denote \(\bar{\mathbf Y}^{\mathrm{obs}}=(\bar Y^{\mathrm{obs}}(0,0),\ldots, \bar Y^{\mathrm{obs}}(2,2))^T\).   For a fixed level \(z_2\) of factor \(B\), the CAME estimator \(\hat{\boldsymbol\tau}_{A\mid z_2}\) of \({\boldsymbol\tau}_{A\mid z_2}\) in (\ref{tauAz}) is
$\hat{\boldsymbol\tau}_{A\mid z_2} = {L}_1\bar{\mathbf Y}^{\mathrm{obs}}(z_2).$ Thus, the global CAME estimator for factor \(A\) is $
\hat{\boldsymbol\tau}_{A\mid B} = (I_3\otimes {L}_1)\bar{\mathbf Y}^{\mathrm{obs}} \triangleq \mathbf L_1\bar{\mathbf Y}^{\mathrm{obs}}$. For a fixed level \(z_1\) of factor \(A\), the CAME estimator for factor \(B\) is $
\hat{\boldsymbol\tau}_{B\mid z_1} = {L}_1\bar{\mathbf Y}^{\mathrm{obs}}(z_1),$ and the global CAME estimator for factor \(B\) is 
$\hat{\boldsymbol\tau}_{B\mid A} = (I_3 \otimes {L}_1)\mathbf{P}_B\bar{\mathbf Y}^{\mathrm{obs}} \triangleq \mathbf L_2\bar{\mathbf Y}^{\mathrm{obs}}.$ The global CAIE estimator of $\boldsymbol\tau_{AB}$ is \(\hat{\boldsymbol\tau}_{AB} = {L}_{12}\bar{\mathbf Y}^{\mathrm{obs}}\).  Let \(S\) denote the \(9\times9\) finite population covariance matrix, and let \(S_{z_2}\) and \(S_{z_1}\) be the \(3\times3\) covariance sub-matrices corresponding to \(\bar{\mathbf Y}(z_2)\) and \(\bar{\mathbf Y}(z_1)\), respectively. 

\begin{theorem}\label{thm2}\rm
In a two-factor design with factors \(A\) and \(B\),  we have $\mathbb{E}[\hat{\boldsymbol\tau}_{A\mid z_2} \mid \mathbf{Y}] = {\boldsymbol\tau}_{A\mid z_2},$ \(\mathbb{E}[\hat{\boldsymbol\tau}_{B\mid z_1} \mid \mathbf{Y}] = {\boldsymbol\tau}_{B\mid z_1}\), \(\mathbb{E}[\hat{\boldsymbol\tau}_{AB} \mid \mathbf{Y}] = {\boldsymbol\tau}_{AB}\) and 
\begin{align*}
\operatorname{Var}(\hat{\boldsymbol\tau}_{A\mid B} \mid \mathbf{Y})
=& \frac{1}{r}\mathbf L_1\operatorname{diag}(S)\mathbf L_1^T - \frac{1}{N}\mathbf L_1 S \mathbf L_1^T,
\\
\operatorname{Var}(\hat{\boldsymbol\tau}_{B\mid A} \mid \mathbf{Y})
=& \frac{1}{r}\mathbf L_2\operatorname{diag}(S)\mathbf L_2^T - \frac{1}{N}\mathbf L_2 S \mathbf L_2^T,
\\
\operatorname{Var}(\hat{\boldsymbol\tau}_{AB} \mid \mathbf{Y})
=& \frac{1}{r}{L}_{12}\operatorname{diag}(S){L}_{12}^T - \frac{1}{N}{L}_{12} S {L}_{12}^T.
\end{align*}
\end{theorem}

\begin{proof} 
 By Lemma \ref{lem1}, it directly follows that the estimators $\hat{\boldsymbol\tau}_{A\mid z_2}$ and $\hat{\boldsymbol\tau}_{B\mid z_1}$ is unbiased for ${\boldsymbol\tau}_{A\mid z_2}$ and ${\boldsymbol\tau}_{B\mid z_1}$. According to Lemma \ref{lem2}, we obtain the following expressions
\begin{align*}
\operatorname{Var}(\hat{\boldsymbol\tau}_{A\mid z_2} \mid \mathbf{Y})
=& \frac{1}{r}{L}_1\operatorname{diag}(S_{z_2}){L}_1^T - \frac{1}{N}{L}_1 S_{z_2} {L}_1^T, \quad z_2\in\{0,1,2\},
\\
\operatorname{Var}(\hat{\boldsymbol\tau}_{B\mid z_1} \mid \mathbf{Y})
=& \frac{1}{r}{L}_1\operatorname{diag}(S_{z_1}){L}_1^T - \frac{1}{N}{L}_1 S_{z_1} {L}_1^T, \quad z_1\in\{0,1,2\}.\end{align*}
The variance matrices are obtained directly from the calculation.
\end{proof} 

For any $3^K$ design ($K \ge 3$) with $Q = 3^K$ treatment combinations $\mathbf{z}_m$ ($m = 1, \dots, Q$) and $N = Qr$. Corresponding to the local average potential outcome vectors $\bar{\mathbf{Y}}(\mathbf{z}_{\overline{k}})$ and $\bar{\mathbf{Y}}(\mathbf{z}_{\overline{jk}})$ in Section~\ref{sec2}, denote the local observed sample mean vectors by $\bar{\mathbf{Y}}^{\mathrm{obs}}(\mathbf{z}_{\overline{k}})$ and $\bar{\mathbf{Y}}^{\mathrm{obs}}(\mathbf{z}_{\overline{jk}})$, and let $S_{\mathbf{z}_{\overline{k}}}$ and $S_{\mathbf{z}_{\overline{jk}}}$ be the corresponding principal $3 \times 3$ and $9 \times 9$ sub-matrices of the $Q \times Q$ covariance matrix $S$. To estimate the CAME (\ref{taukz}) and CAIE (\ref{taujk}), the conditional and global estimators are constructed as follows. 
Given a fixed level combination \(\mathbf{z}_{\overline k}\), the conditional CAME estimator is \(\hat{\boldsymbol\tau}_{k\mid\mathbf z_{\overline k}} = {L}_1\bar{\mathbf Y}^{\mathrm{obs}}(\mathbf z_{\overline k})\). The global CAME estimator is
$$\hat{\boldsymbol\tau}_{k\mid \overline k} = (I_{3^{K-1}} \otimes {L}_1)\mathbf{P}_k\bar{\mathbf Y}^{\mathrm{obs}} \triangleq \mathbf L_k\bar{\mathbf Y}^{\mathrm{obs}},$$
where \(\mathbf{P}_k\) is the orthogonal permutation matrix. Similarly, given \(\mathbf{z}_{\overline{jk}}\), the conditional CAIE estimator is \(\hat{\boldsymbol\tau}_{jk\mid\mathbf z_{\overline{jk}}} = {L}_{12}\bar{\mathbf Y}^{\mathrm{obs}}(\mathbf z_{\overline{jk}})\). The global CAIE estimator is
$$\hat{\boldsymbol\tau}_{jk\mid \overline{jk}} = (I_{3^{K-2}} \otimes {L}_{12})\mathbf{P}_{jk}\bar{\mathbf Y}^{\mathrm{obs}} \triangleq \mathbf L_{jk}\bar{\mathbf Y}^{\mathrm{obs}}.$$

\begin{theorem}\label{thm3}\rm
For a \(3^K\) design, the conditional and global CAME and CAIE estimators are unbiased, namely,
\[
\mathbb{E}[\hat{\boldsymbol\tau}_{k\mid\mathbf z_{\overline k}} \mid \mathbf{Y}] = \boldsymbol\tau_{k\mid\mathbf z_{\overline k}}, \quad
\mathbb{E}[\hat{\boldsymbol\tau}_{jk\mid\mathbf z_{\overline{jk}}} \mid \mathbf{Y}] = \boldsymbol\tau_{jk\mid\mathbf z_{\overline{jk}}}, \quad
\mathbb{E}[\hat{\boldsymbol\tau}_{k\mid\overline k} \mid \mathbf{Y}] = \boldsymbol\tau_{k\mid\overline k}, \quad
\mathbb{E}[\hat{\boldsymbol\tau}_{jk\mid\overline{jk}} \mid \mathbf{Y}] = \boldsymbol\tau_{jk\mid\overline{jk}},
\]
and their variance matrices are given by
\begin{align*}
\operatorname{Var}(\hat{\boldsymbol\tau}_{k\mid\mathbf z_{\overline k}} \mid \mathbf{Y})
&= \frac{1}{r}L_1\operatorname{diag}(S_{\mathbf{z}_{\overline k}})L_1^T - \frac{1}{N}L_1 S_{\mathbf{z}_{\overline k}} L_1^T, \\
\operatorname{Var}(\hat{\boldsymbol\tau}_{jk\mid\mathbf z_{\overline{jk}}} \mid \mathbf{Y})
&= \frac{1}{r}L_{12}\operatorname{diag}(S_{\mathbf{z}_{\overline{jk}}})L_{12}^T - \frac{1}{N}L_{12} S_{\mathbf{z}_{\overline{jk}}} L_{12}^T, \\
\operatorname{Var}(\hat{\boldsymbol\tau}_{k\mid\overline k} \mid \mathbf{Y})
&= \frac{1}{r}\mathbf L_k\operatorname{diag}(S)\mathbf L_k^T - \frac{1}{N}\mathbf L_k S \mathbf L_k^T, \\
\operatorname{Var}(\hat{\boldsymbol\tau}_{jk\mid\overline{jk}} \mid \mathbf{Y})
&= \frac{1}{r}\mathbf L_{jk}\operatorname{diag}(S)\mathbf L_{jk}^T - \frac{1}{N}\mathbf L_{jk} S \mathbf L_{jk}^T.
\end{align*}
\end{theorem}

\begin{proof}
Since all four estimators are linear contrasts of the observed sample mean vector \(\bar{\mathbf{Y}}^{\mathrm{obs}}\) (or its sub-vectors \(\bar{\mathbf{Y}}^{\mathrm{obs}}(\mathbf{z}_{\overline{k}})\) and \(\bar{\mathbf{Y}}^{\mathrm{obs}}(\mathbf{z}_{\overline{jk}})\)), their unbiasedness follows directly from Lemma~\ref{lem1} and the linearity of expectation. Note that \(S_{\mathbf{z}_{\overline{k}}}\) and \(S_{\mathbf{z}_{\overline{jk}}}\) are the covariance submatrices corresponding to \(\bar{\mathbf{Y}}^{\mathrm{obs}}(\mathbf{z}_{\overline{k}})\) and \(\bar{\mathbf{Y}}^{\mathrm{obs}}(\mathbf{z}_{\overline{jk}})\). Applying Lemma~\ref{lem2} together with the linear transformation property of covariance yields the four variance matrices directly.
\end{proof}

\begin{remark}\rm
Because the permutation matrices \(\mathbf{P}_k\) and \(\mathbf{P}_{jk}\) are orthogonal, \(\mathbf{P}_k^T\mathbf{P}_k=\mathbf{P}_{jk}^T\mathbf{P}_{jk}=I_Q\), they only reorder the rows and columns of \(S\) without altering its algebraic structure. Consequently, both global variance matrices \(\operatorname{Var}(\hat{\boldsymbol\tau}_{k\mid\overline k} \mid \mathbf{Y})\) and \(\operatorname{Var}(\hat{\boldsymbol\tau}_{jk\mid\overline{jk}} \mid \mathbf{Y})\) admit block-partitioned structures whose diagonal blocks are exactly the conditional variance matrices \(\operatorname{Var}(\hat{\boldsymbol\tau}_{k\mid\mathbf z_{\overline k}} \mid \mathbf{Y})\) and \(\operatorname{Var}(\hat{\boldsymbol\tau}_{jk\mid\mathbf z_{\overline{jk}}} \mid \mathbf{Y})\) across all level combinations of the remaining factors.
\end{remark}

To estimate the variance matrices derived in Theorem \ref{thm3}, define a within-group sample variance for treatment combination \(\mathbf z_m\) as
\begin{equation*}
	s^2(\mathbf z_m)
	=
	\frac{1}{r-1}
	\sum_{i=1}^N
	W_i(\mathbf z_m)
	\bigl(Y_i(\mathbf z_m)-\bar Y^{\mathrm{obs}}(\mathbf z_m)\bigr)^2.
\end{equation*}
Since \(\mathbb{E}[s^2(\mathbf z_m)\mid \mathbf{Y}]=S_{mm}\), the marginal variance term in Theorem~\ref{thm3} is directly estimable. Omitting the unidentifiable cross-treatment covariance term and replacing \(S_{mm}\) with \(s^2(\mathbf z_m)\), the Neymanian variance estimators for the conditional CAME and CAIE estimators are defined as
\begin{equation} \label{def:ney}
	\widehat{\operatorname{Var}}_{\mathrm{ney}}(\hat{\boldsymbol\tau}_{k\mid\mathbf z_{\overline k}})
	=
	\frac{1}{r}{L}_1\operatorname{diag}(s^2_{\mathbf{z}_{\overline k}}){L}_1^T,
	\qquad
	\widehat{\operatorname{Var}}_{\mathrm{ney}}(\hat{\boldsymbol\tau}_{jk\mid\mathbf z_{\overline{jk}}})
	=
	\frac{1}{r}{L}_{12}\operatorname{diag}(s^2_{\mathbf{z}_{\overline{jk}}}){L}_{12}^T.
\end{equation}
Thus, the corresponding Neymanian variance estimators for the global CAME and CAIE estimators are defined analogously as
\[
\widehat{\operatorname{Var}}_{\mathrm{ney}}(\hat{\boldsymbol\tau}_{k\mid\overline k})
=
\frac{1}{r}\mathbf L_k\operatorname{diag}\bigl(s^2(\mathbf{z}_1),\ldots,s^2(\mathbf{z}_Q)\bigr)\mathbf L_k^T,
\qquad
\widehat{\operatorname{Var}}_{\mathrm{ney}}(\hat{\boldsymbol\tau}_{jk\mid\overline{jk}})
=
\frac{1}{r}\mathbf L_{jk}\operatorname{diag}\bigl(s^2(\mathbf{z}_1),\ldots,s^2(\mathbf{z}_Q)\bigr)\mathbf L_{jk}^T.
\]

\begin{corollary}\label{cor:conservative}\rm
The Neymanian variance estimators for both the conditional and global CAME and CAIE estimators are conservative in expectation, in the sense that the differences between their expectations and the corresponding true variance matrices are positive semidefinite:
\begin{align*}
\mathbb{E}\bigl[\widehat{\operatorname{Var}}_{\mathrm{ney}}(\hat{\boldsymbol\tau}_{k\mid\mathbf z_{\overline k}}) \mid \mathbf{Y}\bigr]
- \operatorname{Var}(\hat{\boldsymbol\tau}_{k\mid\mathbf z_{\overline k}} \mid \mathbf{Y})
&= \frac{1}{N}L_1 S_{\mathbf{z}_{\overline k}} L_1^T \succeq 0, \\
\mathbb{E}\bigl[\widehat{\operatorname{Var}}_{\mathrm{ney}}(\hat{\boldsymbol\tau}_{jk\mid\mathbf z_{\overline{jk}}}) \mid \mathbf{Y}\bigr]
- \operatorname{Var}(\hat{\boldsymbol\tau}_{jk\mid\mathbf z_{\overline{jk}}} \mid \mathbf{Y})
&= \frac{1}{N}L_{12} S_{\mathbf{z}_{\overline{jk}}} L_{12}^T \succeq 0, \\
\mathbb{E}\bigl[\widehat{\operatorname{Var}}_{\mathrm{ney}}(\hat{\boldsymbol\tau}_{k\mid\overline k}) \mid \mathbf{Y}\bigr]
- \operatorname{Var}(\hat{\boldsymbol\tau}_{k\mid\overline k} \mid \mathbf{Y})
&= \frac{1}{N}\mathbf L_k S \mathbf L_k^T \succeq 0, \\
\mathbb{E}\bigl[\widehat{\operatorname{Var}}_{\mathrm{ney}}(\hat{\boldsymbol\tau}_{jk\mid\overline{jk}}) \mid \mathbf{Y}\bigr]
- \operatorname{Var}(\hat{\boldsymbol\tau}_{jk\mid\overline{jk}} \mid \mathbf{Y})
&= \frac{1}{N}\mathbf L_{jk} S \mathbf L_{jk}^T \succeq 0,
\end{align*}
where \(\succeq 0\) denotes positive semidefiniteness of a symmetric matrix.
\end{corollary}

\begin{proof}
Because \(\mathbb{E}[s^2(\mathbf z_m)\mid \mathbf{Y}] = S_{mm}\) for all \(m=1,\dots,Q\), taking expectations of the Neymanian variance estimators yields \(\frac{1}{r}L_1\operatorname{diag}(S_{\mathbf{z}_{\overline k}})L_1^T\), \(\frac{1}{r}L_{12}\operatorname{diag}(S_{\mathbf{z}_{\overline{jk}}})L_{12}^T\), \(\frac{1}{r}\mathbf L_k\operatorname{diag}(S)\mathbf L_k^T\), and \(\frac{1}{r}\mathbf L_{jk}\operatorname{diag}(S)\mathbf L_{jk}^T\), respectively. Subtracting the corresponding exact variance matrices in Theorem~\ref{thm3} directly produces the four difference matrices above. Since the finite-population covariance matrix \(S\) and its  sub-matrices \(S_{\mathbf{z}_{\overline k}}\) and \(S_{\mathbf{z}_{\overline{jk}}}\) are positive semidefinite, all four difference matrices are positive semidefinite.
\end{proof}

Following the finite population asymptotic framework of \citet{lu2016covariate}, proving the asymptotic normality of CAME and CAIE estimators requires the following regularity conditions.

\begin{assumption} 	\rm 
	\label{asmp:centering}
	The finite population average potential outcomes satisfy \(\bar{\mathbf Y} =  0\). This condition serves only to simplify notation and does not affect the asymptotic properties.
\end{assumption}

\begin{assumption}
	\label{asmp:balanced}  	\rm 
	Each treatment combination is assigned the same sample size \(r=N/Q\), and \(r\to\infty\) as \(N\to\infty\).
\end{assumption}

\begin{assumption}
	\label{asmp:second_moment}
	\rm 
	Under Assumption~\ref{asmp:centering}, as \(N\to\infty\), all second moments of the potential outcomes converge to finite constants, i.e.,
	\[
	\frac{1}{N}\sum_{i=1}^N Y_i(\mathbf z_m)Y_i(\mathbf z_{m'}) \to S_{mm'}, \quad m,m'=1,\dots,Q,
	\]
	where \(S_{mm}>0\) for all \(m=1,\dots,Q\).
\end{assumption}

\begin{assumption}
	\label{asmp:fourth_moment}
	\rm 
	There exists a constant \(M<\infty\) such that 
	$\frac{1}{N}\sum_{i=1}^N Y_i^4(\mathbf z_m) \le M$ for all \(N\) and all $\mathbf z_m$.
\end{assumption}
\begin{assumption}
	\label{asmp:nondegeneracy}
	\rm 
	Let \(V_{\mathbf{z}_{\overline k}} = Q\operatorname{diag}(S_{\mathbf{z}_{\overline k}}) - S_{\mathbf{z}_{\overline k}}\) and \(V_{\mathbf{z}_{\overline{jk}}} = Q\operatorname{diag}(S_{\mathbf{z}_{\overline{jk}}}) - S_{\mathbf{z}_{\overline{jk}}}\). For each row \(\mathbf c^{T}\) of the conditional contrast matrices \({L}_1\) and \({L}_{12}\), which satisfies \(\mathbf 1^{T}\mathbf c=0\), we have \(\mathbf c^{T}V_{\mathbf{z}_{\overline k}}\mathbf c>0\) and \(\mathbf c^{T}V_{\mathbf{z}_{\overline{jk}}}\mathbf c>0\).
\end{assumption}

\begin{theorem}
    \label{thm:asymptotic_normality_conditional}
    \rm 
    Under Assumptions~\ref{asmp:centering}--\ref{asmp:fourth_moment}, the conditional and global CAME and CAIE estimators are asymptotically normal:
    \[
    \sqrt{N}(\hat{\boldsymbol\tau}_{k\mid\mathbf z_{\overline k}} - \boldsymbol\tau_{k\mid\mathbf z_{\overline k}}) \xrightarrow{d} \mathcal N(\mathbf 0, \Sigma_{k\mid\mathbf z_{\overline k}}),\qquad
    \sqrt{N}(\hat{\boldsymbol\tau}_{jk\mid\mathbf z_{\overline{jk}}} - \boldsymbol\tau_{jk\mid\mathbf z_{\overline{jk}}}) \xrightarrow{d} \mathcal N(\mathbf 0, \Sigma_{jk\mid\mathbf z_{\overline{jk}}}),
    \]
    \[
    \sqrt{N}(\hat{\boldsymbol\tau}_{k\mid\overline k} - \boldsymbol\tau_{k\mid\overline k}) \xrightarrow{d} \mathcal N(\mathbf 0, \Sigma_{k\mid\overline k}),\qquad
    \sqrt{N}(\hat{\boldsymbol\tau}_{jk\mid\overline{jk}} - \boldsymbol\tau_{jk\mid\overline{jk}}) \xrightarrow{d} \mathcal N(\mathbf 0, \Sigma_{jk\mid\overline{jk}}),
    \]
    where 
\begin{align*}
&\Sigma_{k\mid\mathbf z_{\overline k}} = L_1 \bigl(Q\operatorname{diag}(S_{\mathbf{z}_{\overline k}}) - S_{\mathbf{z}_{\overline k}}\bigr) L_1^{T}, \ \ \Sigma_{jk\mid\mathbf z_{\overline{jk}}} = L_{12} \bigl(Q\operatorname{diag}(S_{\mathbf{z}_{\overline{jk}}}) - S_{\mathbf{z}_{\overline{jk}}}\bigr) L_{12}^{T},  \\&\Sigma_{k\mid\overline k} = \mathbf L_k \bigl(Q\operatorname{diag}(S) - S\bigr) \mathbf L_k^{T},\ \ \Sigma_{jk\mid\overline{jk}} = \mathbf L_{jk} \bigl(Q\operatorname{diag}(S) - S\bigr) \mathbf L_{jk}^{T}.
\end{align*}
\end{theorem}

\begin{proof}
	Under Assumptions~\ref{asmp:centering}--\ref{asmp:fourth_moment}, with equal treatment proportions \(r/N = 1/Q\), \citet[Lemma 2]{lu2016covariate} and Lemma~\ref{lem2} imply that the sample mean vector satisfies
	\[
	\sqrt{N}(\bar{\mathbf Y}^{\mathrm{obs}} - \bar{\mathbf Y}) \xrightarrow{d} \mathcal N\bigl(\mathbf 0,\, Q\operatorname{diag}(S) - S\bigr).
	\]
	Since \(\bar{\mathbf Y}^{\mathrm{obs}}(\mathbf z_{\overline k})\) and \(\bar{\mathbf Y}^{\mathrm{obs}}(\mathbf z_{\overline{jk}})\) are sub-vectors of \(\bar{\mathbf Y}^{\mathrm{obs}}\), their centered and scaled versions are also asymptotically normal with limiting covariance sub-matrices \(Q\operatorname{diag}(S_{\mathbf{z}_{\overline k}}) - S_{\mathbf{z}_{\overline k}}\) and \(Q\operatorname{diag}(S_{\mathbf{z}_{\overline{jk}}}) - S_{\mathbf{z}_{\overline{jk}}}\), respectively. Because the conditional and global CAME and CAIE estimators are fixed linear contrasts of these vectors, the results follow immediately from the continuous mapping theorem.
\end{proof}

Inference often focuses on the scalar components of the conditional CAME and CAIE vectors. For a specific level \(z_k \in \{1,2\}\) and a specific combination \((z_j,z_k) \in \{1,2\}^2\), the target parameters are \(\tau_k(z_k\mid\mathbf z_{\overline k})\) and \(\tau_{jk}(z_j,z_k\mid\mathbf z_{\overline{jk}})\), with estimators \(\hat\tau_k(z_k\mid\mathbf z_{\overline k}) = \mathbf c^{T}\bar{\mathbf Y}^{\mathrm{obs}}(\mathbf z_{\overline k})\) and \(\hat\tau_{jk}(z_j,z_k\mid\mathbf z_{\overline{jk}}) = \mathbf c^{T}\bar{\mathbf Y}^{\mathrm{obs}}(\mathbf z_{\overline{jk}})\), respectively, where \(\mathbf c^{T}\) denotes the corresponding row vector of \({L}_1\) or \({L}_{12}\). Define  Neymanian standardized statistics as
\[
Z_{\mathrm{ney} \mid \overline k} = \frac{\hat\tau_k(z_k\mid\mathbf z_{\overline k}) - \tau_k(z_k\mid\mathbf z_{\overline k})}{\sqrt{\widehat{\operatorname{Var}}_{\mathrm{ney}}(\hat\tau_k(z_k\mid\mathbf z_{\overline k}))}},
\ \
Z_{\mathrm{ney} \mid \overline {jk}} = \frac{\hat\tau_{jk}(z_j,z_k\mid\mathbf z_{\overline{jk}}) - \tau_{jk}(z_j,z_k\mid\mathbf z_{\overline{jk}})}{\sqrt{\widehat{\operatorname{Var}}_{\mathrm{ney}}(\hat\tau_{jk}(z_j,z_k\mid\mathbf z_{\overline{jk}}))}}.
\]

\begin{corollary}
	\label{cor:ney_conservative}
	\rm 
	Under Assumptions~\ref{asmp:centering}--\ref{asmp:nondegeneracy}, the standardized statistics satisfy
	\[
	Z_{\mathrm{ney} \mid \overline {k}} \xrightarrow{d} \mathcal N\!\left(0,\ \frac{\mathbf c^{T}V_{\mathbf{z}_{\overline k}}\mathbf c}{Q\,\mathbf c^{T}\operatorname{diag}(S_{\mathbf{z}_{\overline k}})\mathbf c}\right),
	\ \
	Z_{\mathrm{ney} \mid \overline {jk}} \xrightarrow{d} \mathcal N\!\left(0,\ \frac{\mathbf c^{T}V_{\mathbf{z}_{\overline{jk}}}\mathbf c}{Q\,\mathbf c^{T}\operatorname{diag}(S_{\mathbf{z}_{\overline{jk}}})\mathbf c}\right),
	\]
	where both limiting variances are no greater than \(1\).
\end{corollary}

\begin{proof}
Expanding the squared deviations and using \(\sum_{i=1}^N W_i(\mathbf z_m) = r\) together with \(\sum_{i=1}^N W_i(\mathbf z_m)Y_i(\mathbf z_m) = r\bar Y^{\mathrm{obs}}(\mathbf z_m)\), the within-group sample variance \(s^2(\mathbf z_m)\) admits the representation
\[
s^2(\mathbf z_m)
= \frac{r}{r-1}\left[\frac{1}{r}\sum_{i=1}^N W_i(\mathbf z_m)Y_i^2(\mathbf z_m) - \bigl(\bar Y^{\mathrm{obs}}(\mathbf z_m)\bigr)^2\right].
\]
Under Assumptions~\ref{asmp:centering}--\ref{asmp:second_moment}, Lemmas~\ref{lem1} and \ref{lem2} imply \(\mathbb E[\bar Y^{\mathrm{obs}}(\mathbf z_m)\mid \mathbf Y] = 0\) and \(\operatorname{Var}(\bar Y^{\mathrm{obs}}(\mathbf z_m)\mid \mathbf Y) = (r^{-1} - N^{-1})S_{mm} \to 0\), which yields \(\bar Y^{\mathrm{obs}}(\mathbf z_m) \xrightarrow{p} 0\) by Chebyshev's inequality. For the sample second moment, Lemma~\ref{lem1} and Assumption~\ref{asmp:second_moment} give
\[
\mathbb E\!\left[\frac{1}{r}\sum_{i=1}^N W_i(\mathbf z_m)Y_i^2(\mathbf z_m)\,\Big|\,\mathbf Y\right]
= \frac{1}{N}\sum_{i=1}^N Y_i^2(\mathbf z_m) \to S_{mm}.
\]
Applying Lemma~\ref{lem2} to \(Y_i^2(\mathbf z_m)\) together with Assumptions~\ref{asmp:balanced} and \ref{asmp:fourth_moment} yields
\begin{align*}
\operatorname{Var}\!\left(\frac{1}{r}\sum_{i=1}^N W_i(\mathbf z_m)Y_i^2(\mathbf z_m)\,\Big|\,\mathbf Y\right)
&= \left(\frac{1}{r}-\frac{1}{N}\right)\frac{1}{N-1}\sum_{i=1}^N \left(Y_i^2(\mathbf z_m) - \frac{1}{N}\sum_{l=1}^N Y_l^2(\mathbf z_m)\right)^2 \\
&\le \frac{1}{r}\frac{1}{N-1}\sum_{i=1}^N Y_i^4(\mathbf z_m)
\le \frac{NM}{r(N-1)} \to 0.
\end{align*}
Combining the vanishing variance with the convergence of the conditional expectation, Chebyshev's inequality implies \(\frac{1}{r}\sum_{i=1}^N W_i(\mathbf z_m)Y_i^2(\mathbf z_m) \xrightarrow{p} S_{mm}\). Since \(r/(r-1) \to 1\) and \(\bigl(\bar Y^{\mathrm{obs}}(\mathbf z_m)\bigr)^2 \xrightarrow{p} 0\), it follows that \(s^2(\mathbf z_m) \xrightarrow{p} S_{mm}\) for all \(m=1,\dots,Q\).

For the conditional CAME component \(\hat\tau_k(z_k\mid\mathbf z_{\overline k}) = \mathbf c^{T}\bar{\mathbf Y}^{\mathrm{obs}}(\mathbf z_{\overline k})\), Theorem~\ref{thm:asymptotic_normality_conditional} yields
\[
\sqrt{N}\bigl(\hat\tau_k(z_k\mid\mathbf z_{\overline k}) - \tau_k(z_k\mid\mathbf z_{\overline k})\bigr)
\xrightarrow{d} \mathcal N\bigl(0,\, \mathbf c^{T}V_{\mathbf{z}_{\overline k}}\mathbf c\bigr).
\]
Since \(N=Qr\) and \(s^2(\mathbf z_m) \xrightarrow{p} S_{mm}\), the scaled Neymanian variance estimator satisfies
\[
N\widehat{\operatorname{Var}}_{\mathrm{ney}}\bigl(\hat\tau_k(z_k\mid\mathbf z_{\overline k})\bigr)
= Q\,\mathbf c^{T}\operatorname{diag}(s^2_{\mathbf{z}_{\overline k}})\mathbf c
\xrightarrow{p} Q\,\mathbf c^{T}\operatorname{diag}(S_{\mathbf{z}_{\overline k}})\mathbf c.
\]
Because \(S_{\mathbf{z}_{\overline k}}\) is positive semidefinite and Assumption~\ref{asmp:nondegeneracy} ensures \(\mathbf c^{T}V_{\mathbf{z}_{\overline k}}\mathbf c > 0\), it follows that
\[
Q\,\mathbf c^{T}\operatorname{diag}(S_{\mathbf{z}_{\overline k}})\mathbf c
= \mathbf c^{T}V_{\mathbf{z}_{\overline k}}\mathbf c + \mathbf c^{T}S_{\mathbf{z}_{\overline k}}\mathbf c
\ge \mathbf c^{T}V_{\mathbf{z}_{\overline k}}\mathbf c > 0.
\]
Applying Slutsky's theorem to
$Z_{\mathrm{ney} \mid \overline k}
= \frac{\sqrt{N}\bigl(\hat\tau_k(z_k\mid\mathbf z_{\overline k}) - \tau_k(z_k\mid\mathbf z_{\overline k})\bigr)}{\sqrt{N\widehat{\operatorname{Var}}_{\mathrm{ney}}\bigl(\hat\tau_k(z_k\mid\mathbf z_{\overline k})\bigr)}}$
gives
\[
Z_{\mathrm{ney} \mid \overline k}
\xrightarrow{d} \mathcal N\!\left(0,\ \frac{\mathbf c^{T}V_{\mathbf{z}_{\overline k}}\mathbf c}{Q\,\mathbf c^{T}\operatorname{diag}(S_{\mathbf{z}_{\overline k}})\mathbf c}\right),
\]
whose limiting variance satisfies \(\frac{\mathbf c^{T}V_{\mathbf{z}_{\overline k}}\mathbf c}{Q\,\mathbf c^{T}\operatorname{diag}(S_{\mathbf{z}_{\overline k}})\mathbf c} \le 1\).

Analogously, for the conditional CAIE component \(\hat\tau_{jk}(z_j,z_k\mid\mathbf z_{\overline{jk}}) = \mathbf c^{T}\bar{\mathbf Y}^{\mathrm{obs}}(\mathbf z_{\overline{jk}})\), Theorem~\ref{thm:asymptotic_normality_conditional} gives
\[
\sqrt{N}\bigl(\hat\tau_{jk}(z_j,z_k\mid\mathbf z_{\overline{jk}}) - \tau_{jk}(z_j,z_k\mid\mathbf z_{\overline{jk}})\bigr)
\xrightarrow{d} \mathcal N\bigl(0,\, \mathbf c^{T}V_{\mathbf{z}_{\overline{jk}}}\mathbf c\bigr),
\]
and the consistency of \(s^2(\mathbf z_m)\) yields
\[
N\widehat{\operatorname{Var}}_{\mathrm{ney}}\bigl(\hat\tau_{jk}(z_j,z_k\mid\mathbf z_{\overline{jk}})\bigr)
= Q\,\mathbf c^{T}\operatorname{diag}(s^2_{\mathbf{z}_{\overline{jk}}})\mathbf c
\xrightarrow{p} Q\,\mathbf c^{T}\operatorname{diag}(S_{\mathbf{z}_{\overline{jk}}})\mathbf c
= \mathbf c^{T}V_{\mathbf{z}_{\overline{jk}}}\mathbf c + \mathbf c^{T}S_{\mathbf{z}_{\overline{jk}}}\mathbf c
\ge \mathbf c^{T}V_{\mathbf{z}_{\overline{jk}}}\mathbf c > 0.
\]
By Slutsky's theorem, we have
\[
Z_{\mathrm{ney} \mid \overline{jk}}
= \frac{\sqrt{N}\bigl(\hat\tau_{jk}(z_j,z_k\mid\mathbf z_{\overline{jk}}) - \tau_{jk}(z_j,z_k\mid\mathbf z_{\overline{jk}})\bigr)}{\sqrt{N\widehat{\operatorname{Var}}_{\mathrm{ney}}\bigl(\hat\tau_{jk}(z_j,z_k\mid\mathbf z_{\overline{jk}})\bigr)}}
\xrightarrow{d} \mathcal N\!\left(0,\ \frac{\mathbf c^{T}V_{\mathbf{z}_{\overline{jk}}}\mathbf c}{Q\,\mathbf c^{T}\operatorname{diag}(S_{\mathbf{z}_{\overline{jk}}})\mathbf c}\right),
\]
with limiting variance bounded above by \(1\).
\end{proof}


When the finite-population correction terms are strictly positive, that is, \(\mathbf c^{T}S_{\mathbf{z}_{\overline k}}\mathbf c > 0\) and \(\mathbf c^{T}S_{\mathbf{z}_{\overline{jk}}}\mathbf c > 0\), the limiting variances are strictly less than \(1\). Using the standard normal quantile \(z_{\alpha/2}\), the Wald confidence intervals for \(\tau_k(z_k\mid\mathbf z_{\overline k})\) and \(\tau_{jk}(z_j,z_k\mid\mathbf z_{\overline{jk}})\) are
\[
\hat\tau_k(z_k\mid\mathbf z_{\overline k}) \pm z_{\alpha/2}\sqrt{\widehat{\operatorname{Var}}_{\mathrm{ney}}(\hat\tau_k(z_k\mid\mathbf z_{\overline k}))},\qquad 
\hat\tau_{jk}(z_j,z_k\mid\mathbf z_{\overline{jk}}) \pm z_{\alpha/2}\sqrt{\widehat{\operatorname{Var}}_{\mathrm{ney}}(\hat\tau_{jk}(z_j,z_k\mid\mathbf z_{\overline{jk}}))}.
\]
Together with the limiting variances, this gives
\[
\liminf_{N\to\infty} P\!\Bigl(|\hat\tau_k - \tau_k|\le z_{\alpha/2}\sqrt{\widehat{\operatorname{Var}}_{\mathrm{ney}}(\hat\tau_k)}\Bigr) \ge 1-\alpha,
\qquad 
\liminf_{N\to\infty} P\!\Bigl(|\hat\tau_{jk} - \tau_{jk}|\le z_{\alpha/2}\sqrt{\widehat{\operatorname{Var}}_{\mathrm{ney}}(\hat\tau_{jk})}\Bigr) \ge 1-\alpha.
\]
Hence, the asymptotic coverage probabilities are at least \(1-\alpha\), and the type I error rates are no greater than the nominal level \(\alpha\). The conservativeness of the Neymanian variance estimator thus translates into valid inference for both conditional effects.


\section{Numerical simulations}\label{sec4}

In this section, we conduct finite-population randomization simulations to verify the theoretical properties of the proposed CAME and CAIE estimators, focusing on finite-sample unbiasedness, conservativeness of the Neymanian variance estimator, asymptotic confidence interval coverage, and hypothesis testing performance. We also examine how the finite-population correction term behaves as the number of factors $K$ increases.


For each simulation setting, a potential outcome matrix $\mathbf{Y} = (Y_i(\mathbf{z}_m))_{N \times Q}$ is generated once from a multivariate normal superpopulation and column-centered so that its finite-population mean equals the specified mean $\mu(\mathbf{z}_m)$. Holding $\mathbf{Y}$ fixed, we independently repeat $5000$ Monte Carlo runs of equal-replication complete randomization to evaluate the finite-sample performance of the estimators.  To correspond to distinct inferential targets, we consider three mean structures determined by the first two factors $(z_1, z_2) \in \{0, 1, 2\}^2$: 

(i) A global null structure (\textit{Null}), $\mu(\mathbf{z}) = 10$, where all true main and interaction effects equal zero, used to evaluate empirical type I error rates for both CAME and CAIE.

(ii) An additive main-effect structure (\textit{Additive}), $\mu(\mathbf{z}) = 10 + 0.9z_1 - 0.8z_2$, reducing to $\mu(z_1) = 10 + 0.9z_1$ when $K=1$, where main effects are nonzero while all interaction effects are zero, used to jointly assess empirical power for CAME and type I error rates for CAIE.

(iii) An interactive structure (\textit{Interactive}) for $K \ge 2$, $\mu(\mathbf{z}) = 10 + 0.9z_1 - 0.8z_2 + 0.5z_1 z_2$, where both CAME and CAIE are nonzero, with $\tau_{12}(1,1)=0.5$ and $\tau_{12}(2,2)=2.0$, used to examine power across different effect sizes. 

The error covariance adopts a compound-symmetry (CS) structure with marginal variance $\sigma^2 = 1$, $S_0(\rho) = (1-\rho)I_Q + \rho\mathbf{1}_Q\mathbf{1}_Q^T$, where $\rho \in \{0, 0.5, 1\}$ represent independent errors, moderate correlation, and perfect correlation (homogeneous individual effects), respectively. When $\rho = 1$, $S_0(1)$ is a rank-$1$ singular matrix, and potential outcomes are generated via a common unit-level error $Y_i(\mathbf{z}) = \mu(\mathbf{z}) + \varepsilon_i$ with $\varepsilon_i \sim \mathcal{N}(0,1)$.

Let $\theta_0 = \mathbf{c}^T\bar{\mathbf{Y}}$ denote a scalar target contrast and $\hat\theta_s = \mathbf{c}^T\bar{\mathbf{Y}}_s^{\mathrm{obs}}$ its estimate in the $s$th randomization ($s=1,\ldots,5000$). Point estimation is evaluated by the empirical bias $\mathrm{Bias} = \bar{\hat\theta} - \theta_0$, Monte Carlo standard error $\mathrm{SE} = S_{\hat\theta}/\sqrt{5000}$, and root mean squared error ($\mathrm{RMSE}$), where $\bar{\hat\theta}$ and $S_{\hat\theta}^2$ are the sample mean and sample variance across the $5000$ runs. Variance conservativeness is assessed via the empirical variance ratio $R_V$ and its finite-population theoretical benchmark $R_N$:
\[
R_V = \frac{\frac{1}{5000}\sum_{s=1}^{5000} \widehat{\operatorname{Var}}_{\mathrm{ney}}(\hat\theta_s)}{S_{\hat\theta}^2},
\qquad
R_N = \frac{\frac{1}{r}\mathbf{c}^T\operatorname{diag}(S)\mathbf{c}}{\frac{1}{r}\mathbf{c}^T\operatorname{diag}(S)\mathbf{c} - \frac{1}{N}\mathbf{c}^T S\mathbf{c}} \ge 1,
\]
where $S$ is the fixed finite-population covariance matrix; under exact compound symmetry, its large-sample theoretical value is $R_N(\rho,Q) = (1 - (1-\rho)/Q)^{-1}$. Nominal $95\%$ Wald confidence intervals $\hat\theta_s \pm z_{0.025}\sqrt{\widehat{\operatorname{Var}}_{\mathrm{ney}}(\hat\theta_s)}$ are evaluated by empirical coverage, average width, and the rejection rate of $H_0:\theta_0=0$, which measures the empirical type I error rate when $\theta_0=0$ and empirical power when $\theta_0\neq 0$.


Across all simulation settings with $K \in \{1,2,3\}$ and $r \in \{4,8,12,20,30,50\}$, $94.05\%$ of the estimator biases fall within $\pm 2\,\mathrm{SE}$ of zero, showing no systematic bias and confirming the finite-sample unbiasedness established in Theorem~\ref{thm3}; meanwhile, the RMSE decreases overall at the $r^{-1/2}$ rate. Table~\ref{tab:sim_point_interval} summarizes the point and interval estimation results for representative settings.

\begin{center}
    \captionsetup[table]{skip=9pt}  
    \captionof{table}{Point and interval estimation performance for CAME and CAIE under the interactive scenario.}
    \label{tab:sim_point_interval}
    \setlength{\tabcolsep}{4pt}
    \begin{tabular*}{\linewidth}{@{\extracolsep{\fill}}llllllllll@{}}
        \toprule
        Design & $\rho$ & Effect Component & $r$ & Bias (SE) & RMSE & $R_V$ & $R_N$ & Coverage & Width \\
        \midrule
        $3^2\ (Q=9)$ & $0.5$ &  $\tau_1(1\mid 0)$ & $4$ & $+0.007\ (0.009)$ & $0.662$ & $1.028$ & $1.055$ & $0.906$ & $2.534$ \\
        $3^2\ (Q=9)$ & $0.5$ &  $\tau_{12}(2,2)$ & $4$ & $-0.006\ (0.013)$ & $0.905$ & $1.074$ & $1.051$ & $0.934$ & $3.614$ \\
        $3^2\ (Q=9)$ & $0.0$ &  $\tau_1(1\mid 0)$ & $20$ & $+0.007\ (0.004)$ & $0.291$ & $1.108$ & $1.127$ & $0.957$ & $1.194$ \\
        $3^2\ (Q=9)$ & $0.0$ &  $\tau_{12}(2,2)$ & $20$ & $-0.001\ (0.006)$ & $0.442$ & $1.066$ & $1.108$ & $0.951$ & $1.784$ \\
        $3^2\ (Q=9)$ & $0.5$ &  $\tau_1(1\mid 0)$ & $20$ & $-0.004\ (0.004)$ & $0.318$ & $1.037$ & $1.057$ & $0.947$ & $1.261$ \\
        $3^2\ (Q=9)$ & $0.5$ &  $\tau_{12}(2,2)$ & $20$ & $+0.001\ (0.006)$ & $0.420$ & $1.059$ & $1.060$ & $0.949$ & $1.689$ \\
        $3^2\ (Q=9)$ & $1.0$ &  $\tau_1(1\mid 0)$ & $20$ & $-0.004\ (0.004)$ & $0.305$ & $0.992$ & $1.000$ & $0.942$ & $1.183$ \\
        $3^2\ (Q=9)$ & $1.0$ &  $\tau_{12}(2,2)$ & $20$ & $+0.001\ (0.006)$ & $0.427$ & $1.007$ & $1.000$ & $0.943$ & $1.677$ \\
        $3^3\ (Q=27)$ & $0.5$ &  $\tau_1(1\mid 0,0)$ & $20$ & $-0.004\ (0.004)$ & $0.313$ & $1.040$ & $1.019$ & $0.947$ & $1.243$ \\
        $3^3\ (Q=27)$ & $0.5$ &  $\tau_{12}(2,2\mid 0)$ & $20$ & $+0.004\ (0.006)$ & $0.440$ & $1.032$ & $1.019$ & $0.950$ & $1.749$ \\
        \bottomrule
    \end{tabular*}
\end{center}

Regarding variance conservativeness and interval coverage, the empirical variance ratio $R_V$ closely tracks the finite-population benchmark $R_N$, verifying the expected conservativeness in Corollary~\ref{cor:conservative}. In particular, conservativeness is strongest at $\rho=0$ and diminishes noticeably as $\rho$ increases to $1$ or as $Q$ increases from $9$ to $27$. As shown in Figure~\ref{fig:sim_ci} (left), the normal-approximation Wald intervals exhibit noticeable undercoverage at $r=4$ due to small within-cell degrees of freedom. For $r \ge 20$, coverage reaches or slightly exceeds the nominal $0.95$ level under $\rho=0$ and $\rho=0.5$, whereas mild undercoverage remains under $\rho=1$ because the conservative correction term vanishes (approximately $0.942\text{--}0.943$ at $r=20$, approaching $0.95$ at $r=50$). Figure~\ref{fig:sim_ci} (right) shows that average interval widths shrink overall at the $r^{-1/2}$ rate. Because $\|\mathbf{c}_{\mathrm{CAIE}}\|_2 / \|\mathbf{c}_{\mathrm{CAME}}\|_2  = \sqrt{2}$, the ratio of average interval widths between CAIE and CAME closely matches the theoretical factor $\sqrt{2}$.

\begin{center}
    \captionsetup[figure]{skip=9pt}
    \includegraphics[width=0.96\textwidth]{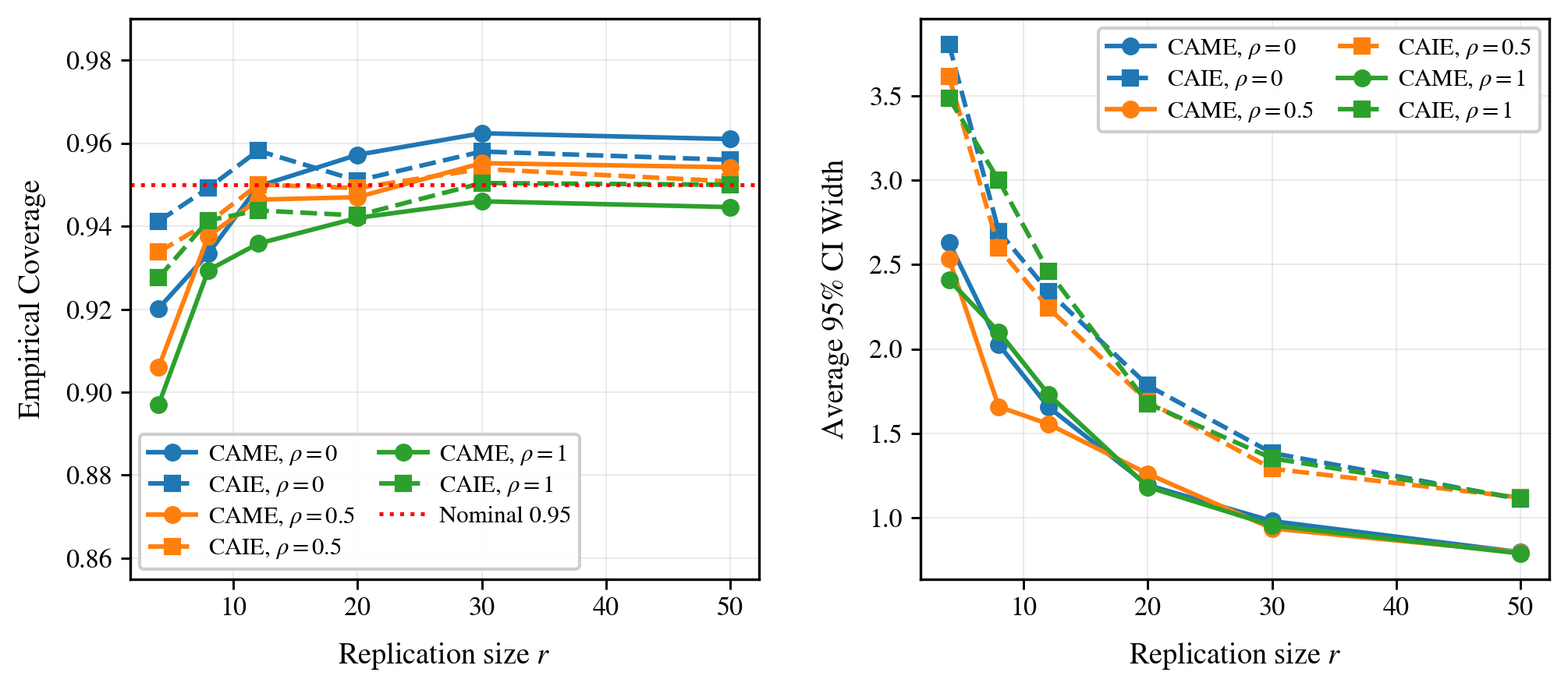}
	\captionof{figure}{ The effect of replication size $r$ for coverage and $95\%$ CI width of CAME and CAIE for a $3^2$ design.}
    \label{fig:sim_ci}
\end{center}

\begin{center}
    \captionsetup[figure]{skip=9pt}
    \includegraphics[width=0.96\textwidth]{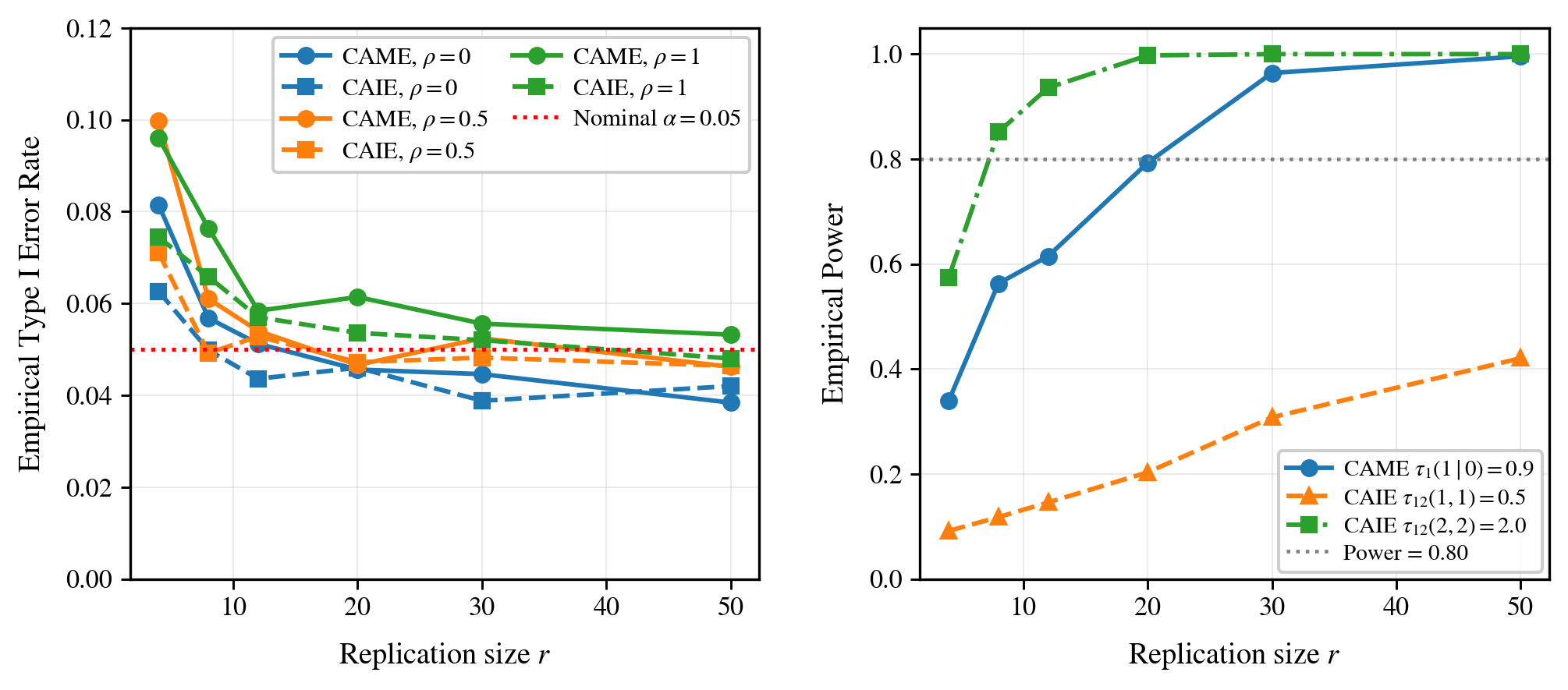}
	\captionof{figure}{ Empirical type I error rates and power  at different $\rho$ for $3^2$ design.}
    \label{fig:sim_test}
\end{center}

\begin{center}
    \captionsetup[table]{skip=9pt}
    \captionof{table}{Empirical type I error rates and power across scenarios under moderate correlation ($\rho=0.5$).}
    \label{tab:sim_test}
    \setlength{\tabcolsep}{4pt}
    \begin{tabular*}{\linewidth}{@{\extracolsep{\fill}}llllll@{}}
        \toprule
        Design & $r$ & Scenario (Metric) & CAME $\tau_1(1\mid \mathbf{0})$ & CAIE $\tau_{12}(1,1\mid \mathbf{0})$ & CAIE $\tau_{12}(2,2\mid \mathbf{0})$ \\
        \midrule
        $3^2\ (Q=9)$ & $4$ & Null (All Type I error) & $0.100$ & $0.074$ & $0.071$ \\
        $3^2\ (Q=9)$ & $4$ & Additive (CAME Power / CAIE Type I) & $0.328$ & $0.069$ & $0.070$ \\
        $3^2\ (Q=9)$ & $4$ & Interactive (All Power) & $0.339$ & $0.092$ & $0.574$ \\
        \midrule
        $3^2\ (Q=9)$ & $20$ & Null (All Type I error) & $0.047$ & $0.049$ & $0.047$ \\
        $3^2\ (Q=9)$ & $20$ & Additive (CAME Power / CAIE Type I) & $0.792$ & $0.045$ & $0.040$ \\
        $3^2\ (Q=9)$ & $20$ & Interactive (All Power) & $0.793$ & $0.203$ & $0.998$ \\
        \midrule
        $3^3\ (Q=27)$ & $20$ & Null (All Type I error) & $0.058$ & $0.054$ & $0.056$ \\
        $3^3\ (Q=27)$ & $20$ & Additive (CAME Power / CAIE Type I) & $0.813$ & $0.049$ & $0.050$ \\
        $3^3\ (Q=27)$ & $20$ & Interactive (All Power) & $0.804$ & $0.206$ & $0.994$ \\
        \bottomrule
    \end{tabular*}
\end{center}

Table~\ref{tab:sim_test} presents the results of hypothesis testing in terms of empirical type I error rates (TIEs) and power for $\rho=0.5$. Under the null hypothesis (the \textit{Null} scenario and CAIE under the \textit{Additive} scenario), noticeable over-rejection occurs at $r=4$. For $r \ge 20$, empirical type I error rates are well controlled around the nominal $0.05$ level under $\rho=0$ and $\rho=0.5$, while slight over-rejection persists under $\rho=1$, consistent with the asymptotic properties in Corollary~\ref{cor:ney_conservative}. Under nonzero effects, empirical power exhibits a clear gradient with respect to both $r$ and effect size (Figure~\ref{fig:sim_test}, right): power for $\tau_{12}(2,2)=2.0$ reaches $0.852$ at $r=8$ and $0.998\text{--}1.000$ for $r \ge 20$; power for $\tau_1(1\mid 0)=0.9$ reaches $0.793$ at $r=20$ and $0.996$ at $r=50$; and power for $\tau_{12}(1,1)=0.5$ reaches $0.421$ at $r=50$. Because the variance of CAIE is twice that of CAME under the equal-variance setting, detecting smaller interaction effects requires larger replication sizes $r$.

\begin{center}
    \captionsetup[table]{skip=9pt}
    \captionof{table}{Effect of increasing the number of factors $K$ on inference for the main effect $\tau_1(1\mid \mathbf{0})$ at fixed $r=20$.}
    \label{tab:sim_K_ext}
   \scriptsize
    \setlength{\tabcolsep}{3.5pt}
    \begin{tabular*}{\linewidth}{@{\extracolsep{\fill}}llllllllllllll@{}}
        \hline
         \multirow{2}{*}{$K$}  & \multirow{2}{*}{$Q=3^K$}  & \multicolumn{4}{c}{$\rho=0$} & \multicolumn{4}{c}{$\rho=0.5$} & \multicolumn{3}{c}{$\rho=1$ ($R_N=1$)} \\
        \cmidrule(lr){3-6}\cmidrule(lr){7-10}\cmidrule(lr){11-13}
      && $R_N(\rho,Q)$ & $R_V$ & TIEs & Power & $R_N(\rho,Q)$ & $R_V$ &  TIEs & Power & $R_V$ &  TIEs & Power \\
       \hline
        $1$ & $3$ & $1.5000$ & $1.559$ & $0.017$ & $0.861$ & $1.2000$ & $1.152$ & $0.039$ & $0.787$ & $1.003$ & $0.057$ & $0.731$ \\
        $2$ & $9$ & $1.1250$ & $1.145$ & $0.042$ & $0.807$ & $1.0588$ & $1.109$ & $0.043$ & $0.792$ & $0.973$ & $0.065$ & $0.857$ \\
        $3$ & $27$ & $1.0385$ & $1.029$ & $0.052$ & $0.830$ & $1.0189$ & $1.008$ & $0.055$ & $0.799$ & $0.982$ & $0.061$ & $0.834$ \\
        $4$ & $81$ & $1.0125$ & $1.013$ & $0.057$ & $0.785$ & $1.0062$ & $1.022$ & $0.053$ & $0.796$ & $1.035$ & $0.053$ & $0.802$ \\
        $5$ & $243$ & $1.0041$ & $0.994$ & $0.057$ & $0.813$ & $1.0021$ & $1.008$ & $0.058$ & $0.816$ & $1.027$ & $0.056$ & $0.818$ \\
        $6$ & $729$ & $1.0014$ & $1.025$ & $0.056$ & $0.818$ & $1.0007$ & $1.007$ & $0.054$ & $0.816$ & $0.961$ & $0.060$ & $0.810$ \\
        $8$ & $6561$ & $1.0002$ & $1.006$ & $0.052$ & $0.814$ & $1.0001$ & $0.990$ & $0.057$ & $0.809$ & $0.996$ & $0.061$ & $0.811$ \\
        $10$ & $59049$ & $1.0000$ & $1.000$ & $0.056$ & $0.816$ & $1.0000$ & $0.972$ & $0.062$ & $0.798$ & $1.020$ & $0.055$ & $0.821$ \\
       \hline
    \end{tabular*}
\end{center}

To examine how an increasing number of treatment combinations $Q = 3^K$ affects the finite-population correction term, we fix $r = 20$ and extend $K$ from $1$ to $10$, holding the remaining $K-2$ factors at the baseline level $0$. Table~\ref{tab:sim_K_ext} and Figure~\ref{fig:sim_K_ext} report the inferential performance for the main effect $\tau_1(1\mid \mathbf{0})$ across $K$. As $K$ increases, the finite-population correction decays rapidly at the $3^{-K}$ rate. Under $\rho=0$, the theoretical variance ratio $R_N(\rho,Q)$ drops from $1.5000$ at $K=1$ to near $1$ for $K \ge 4$, while $R_V$ fluctuates around $1$. Accordingly, empirical type I error rates are clearly stratified by $\rho$ at $K=1$, but converge to a common band around $0.052\text{--}0.062$ for $K \ge 3$, whereas empirical power remains stable around $0.80$.

\begin{center}
    \captionsetup[figure]{skip=9pt}
    \includegraphics[width=0.96\textwidth]{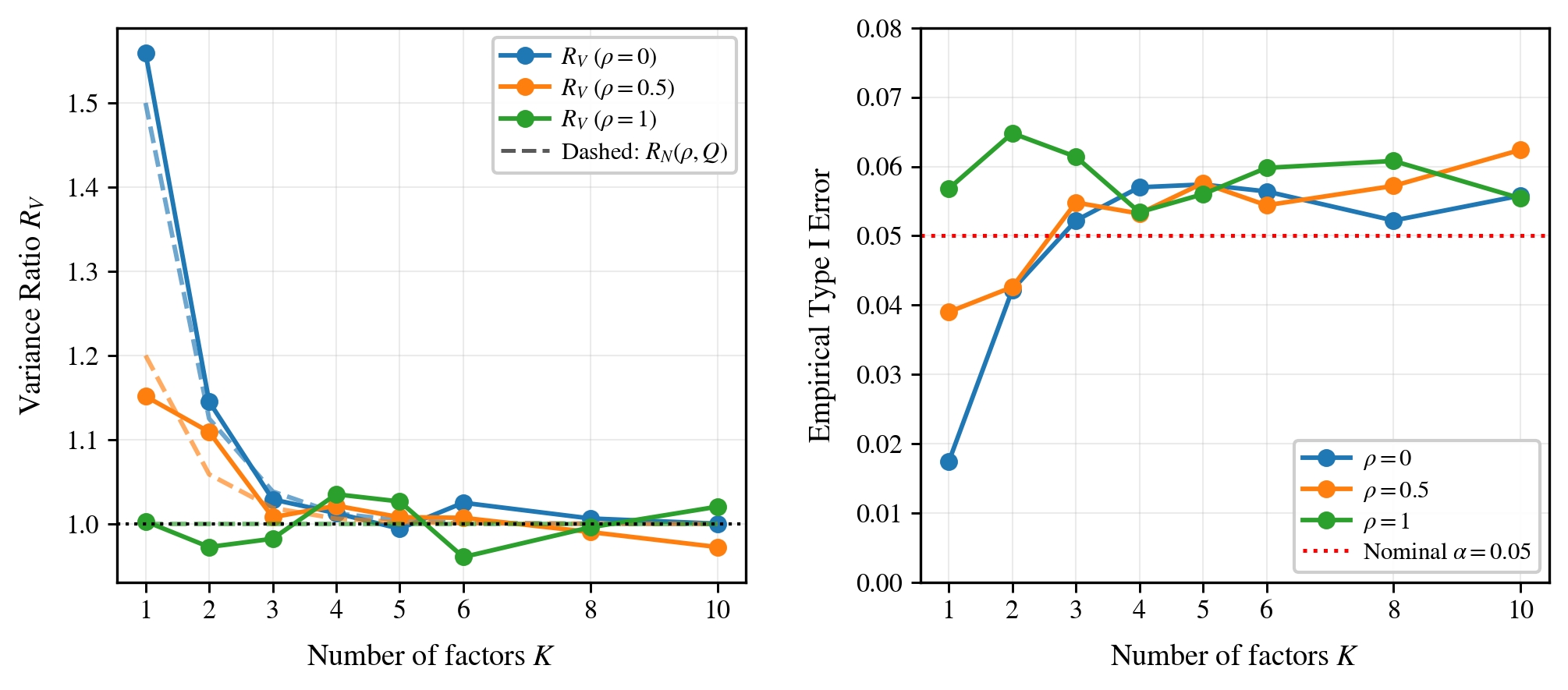}
	\captionof{figure}{ $R_V$ and type I error rates for different $K$ at $r=20$.}
    \label{fig:sim_K_ext}
\end{center}

\section{Randomized case analysis}
\label{sec5}

To demonstrate the practical utility of the proposed conditional causal framework in multi-factor experiments, we analyze two published three-level completely randomized factorial trials: (i) the two-factor ($3^2$) poultry nutrition experiment introduced in Section~\ref{sec:intro} \citep{yan2026calcium}, which illustrates point estimation, Neymanian variance estimation, and $95\%$ Wald confidence intervals for both CAMEs and CAIEs; and (ii) a three-factor ($3^3$) horticultural pot experiment \citep{baiyeri2015growth}, which demonstrates how conditional two-factor interaction effects uncover factor-specific heterogeneity across a third conditioning factor, in direct comparison with traditional analysis of variance (ANOVA).

\subsection{ Two-factor poultry nutrition experiment}

In the $3^2$ dietary mineral trial of \citet{yan2026calcium} introduced in Section~\ref{sec:intro}, Ca and NPP are essential minerals that regulate eggshell formation and ovarian function, and their utilization becomes particularly critical as Beijing You chickens enter the late laying period with declining follicular reserve. In the experiment, $900$ 44-week-old hens of similar initial body weight ($2.13 \pm 0.12$~kg) were completely randomized into $Q=9$ dietary treatment groups, each comprising $r=4$ replicate cages of $25$ hens raised until $58$ weeks of age. At week $58$, one hen per replicate was randomly sampled for ovarian dissection, yielding $r=4$ independent replicate observations per treatment combination. Factor $A$ (dietary Ca) has three levels, $3.0\%$, $3.4\%$, and $3.8\%$ coded as $z_1 \in \{0,1,2\}$ with $3.0\%$ as baseline $0$, and factor $B$ (dietary NPP) has three levels, $0.31\%$, $0.36\%$, and $0.41\%$ coded as $z_2 \in \{0,1,2\}$ with $0.31\%$ as baseline $0$. The outcome $Y$ is the count of small yellow follicles ($6$--$8$~mm in diameter) at week $58$, whose group sample means and within-group standard deviations are reported in Table~\ref{tab:layer}.  \citet{yan2026calcium} sought to identify an appropriate dietary Ca-to-NPP balance for aged laying hens. Under a traditional two-way ANOVA, the main effect of Ca was not statistically significant ($p=0.104$), whereas the main effect of NPP ($p=0.021$) and the $\text{Ca}\times\text{NPP}$ interaction ($p=0.033$) were significant. However, global $F$-tests alone do not quantify how the causal effect of one mineral changes in magnitude or direction at specific dose levels of the other.

Applying our randomization-based estimators and Neymanian variance formulas to the summary statistics in Table~\ref{tab:layer} yields the CAME and CAIE estimates in Table~\ref{tab:byc_came}.  Comparing these with the traditional analysis immediately reveals its limitations: the ``non-significant main effect of Ca'' reported in the original study actually arises from the cancellation of positive and negative effects in marginal averaging. The conditional main effects of Ca undergo a pronounced sign reversal across NPP levels, indicating that the direction of the Ca effect depends strongly on NPP supply. Similarly, the interaction effect summarized by a single $p$-value in the original study is decomposed into four conditional components, all of which are significantly positive, with the synergistic peak located precisely at the intermediate combination ($3.4\%$ Ca $\times 0.36\%$ NPP, $\hat{\tau}_{AB}(1,1)=+23.50$), an intermediate extremum that two-level endpoint designs would completely miss.  

Methodologically, the proposed Neymanian variance estimator uses each group's within-group variance without relying on homoskedasticity and remains robust even when the standard deviations differ substantially across the nine treatment groups ($3.50$ to $8.81$). The small replication size ($r=4$) leads to mild undercoverage of the Wald intervals, so components close to the zero boundary (e.g., $\hat{\tau}_A(2\mid2)$ and $\hat{\tau}_B(2\mid2)$) should be interpreted exploratorily, whereas the core significant components ($\hat{\tau}_A(1\mid1)$, $\hat{\tau}_B(1\mid1)$, and $\hat{\tau}_{AB}(1,1)$) still provide reliable evidence.   

\begin{center}
    \captionsetup[table]{skip=9pt}
    \captionof{table}{Point estimates, Neymanian standard errors, and $95\%$ Wald confidence intervals for CAMEs and CAIEs on small yellow follicle counts.}
    \label{tab:byc_came}
    \setlength{\tabcolsep}{3.5pt}
    \begin{tabular*}{\linewidth}{@{\extracolsep{\fill}}llrrrr@{}}
        \toprule
        Effect class & Target component & $\hat{\theta}$ & $\mathrm{SE}_{\mathrm{ney}}$ & $Z_{\mathrm{ney}}$ & $95\%$ Wald CI \\
        \midrule
        \multirow{6}{*}{$\hat{\boldsymbol\tau}_{A\mid B}$}
        & $\hat{\tau}_A(1\mid 0)$ & $-7.75$ & $5.24$ & $-1.48$ & $[-18.03,\ 2.53]$ \\
        & $\hat{\tau}_A(2\mid 0)$ & $-6.50$ & $5.49$ & $-1.18$ & $[-17.26,\ 4.26]$ \\
        & $\hat{\tau}_A(1\mid 1)$ & $+15.75$ & $3.61$ & $4.36$ & $[+8.67,\ +22.83]$ \\
        & $\hat{\tau}_A(2\mid 1)$ & $+15.00$ & $4.56$ & $3.29$ & $[+6.06,\ +23.94]$ \\
        & $\hat{\tau}_A(1\mid 2)$ & $+10.00$ & $3.95$ & $2.53$ & $[+2.25,\ +17.75]$ \\
        & $\hat{\tau}_A(2\mid 2)$ & $+8.75$ & $4.47$ & $1.96$ & $[-0.01,\ +17.51]$ \\
        \midrule
        \multirow{6}{*}{$\hat{\boldsymbol\tau}_{B\mid A}$}
        & $\hat{\tau}_B(1\mid 0)$ & $-6.00$ & $4.37$ & $-1.37$ & $[-14.56,\ 2.56]$ \\
        & $\hat{\tau}_B(2\mid 0)$ & $-5.25$ & $4.83$ & $-1.09$ & $[-14.72,\ 4.22]$ \\
        & $\hat{\tau}_B(1\mid 1)$ & $+17.50$ & $4.63$ & $3.78$ & $[+8.43,\ +26.57]$ \\
        & $\hat{\tau}_B(2\mid 1)$ & $+12.50$ & $4.45$ & $2.81$ & $[+3.78,\ +21.22]$ \\
        & $\hat{\tau}_B(1\mid 2)$ & $+15.50$ & $5.65$ & $2.74$ & $[+4.43,\ +26.57]$ \\
        & $\hat{\tau}_B(2\mid 2)$ & $+10.00$ & $5.18$ & $1.93$ & $[-0.15,\ +20.15]$ \\
        \midrule
        \multirow{4}{*}{$\hat{\boldsymbol\tau}_{AB}$}
        & $\hat{\tau}_{AB}(1,1)$ & $+23.50$ & $6.37$ & $3.69$ & $[+11.02,\ +35.98]$ \\
        & $\hat{\tau}_{AB}(1,2)$ & $+17.75$ & $6.57$ & $2.70$ & $[+4.88,\ +30.62]$ \\
        & $\hat{\tau}_{AB}(2,1)$ & $+21.50$ & $7.14$ & $3.01$ & $[+7.51,\ +35.49]$ \\
        & $\hat{\tau}_{AB}(2,2)$ & $+15.25$ & $7.08$ & $2.15$ & $[+1.37,\ +29.13]$ \\
        \bottomrule
    \end{tabular*}
\end{center}  

\subsection{ Three-factor horticultural pot experiment }

Leaves of \textit{Moringa oleifera} provide rich dietary protein, whose accumulation depends on matching organic fertilization with irrigation frequency across genetic accessions. \citet{baiyeri2015growth} conducted an equal-replication completely randomized $3^3$ pot experiment: $Q=27$, $r=3$, totaling $N=81$ 18-L nursery buckets. Factor $1$ is pig manure rate $z_1\in\{0,1,2\}$, corresponding to $0$, $10$, and $20$~t/ha (with $0$~t/ha as baseline $0$); factor $2$ is watering interval $z_2\in\{0,1,2\}$, corresponding to $3$, $4$, and $5$~d (with $3$~d as baseline $0$); and factor $3$ is \textit{Moringa} accession $z_3\in\{0,1,2\}$, corresponding to Awo-anekpa, Idere, and Kano, respectively. The outcome $Y$ is air-dried leaf crude protein content (\%) at week $21$. Treating accession $z_3$ as the conditioning factor, we examine how the conditional two-factor interaction vector of manure rate $\times$ watering interval, $\boldsymbol{\tau}_{12\mid z_3}$, varies across accessions. Table~\ref{tab:moringa_means} lists the cell means for all $27$ treatment combinations reported by \citet{baiyeri2015growth}.  The original study aimed to evaluate the growth performance and leaf nutrient quality of three  \textit{Moringa oleifera} accessions under varied pig manure rates and watering intervals, providing a basis for water and fertilizer management of potted \textit{Moringa}. Regarding crude protein, ANOVA  showed that only the main effect of accession was significant, with Kano and Idere significantly higher than Awo-Anekpa. The main effects of manure rate and watering interval and their two-way interaction were all non-significant, whereas the three-way interaction of accession $\times$ manure rate $\times$ watering interval was significant. The original paper only reported that crude protein content across the $27$ combinations ranged from $14.5\%$ to $32.8\%$, noting that there was ``no consistent trend'' in the variation.

Because the original paper provides only the $27$ cell means without within-group standard deviations, this paper strictly adheres to the design-based inference principle without assuming homoskedasticity and performs only unbiased point estimation. Based on the $27$ cell means of crude protein, we compute the $12$ conditional interaction components $\hat{\boldsymbol{\tau}}_{12\mid z_3}$ of ``manure rate $\times$ watering interval'' across the three accessions, with the results summarized in Table~\ref{tab:moringa}. 

\begin{center}
    \captionsetup[table]{skip=9pt}
    \captionof{table}{Mean leaf crude protein content (\%) of \textit{Moringa oleifera} across the $27$ treatment combinations.}
    \label{tab:moringa_means}
    \setlength{\tabcolsep}{4pt}
    \renewcommand{\arraystretch}{1.1}
    \begin{tabular*}{\linewidth}{@{\extracolsep{\fill}}lllll@{}}
        \toprule
        \multirow{2}{*}{Accession ($z_3$)} & \multirow{2}{*}{Pig manure ($z_1$)} & \multicolumn{3}{c}{Watering interval ($z_2$)} \\
        \cmidrule(lr){3-5}
        & & $3$~d ($z_2=0$) & $4$~d ($z_2=1$) & $5$~d ($z_2=2$) \\
        \midrule
        \multirow{3}{*}{Awo-anekpa ($z_3=0$)}
        & $0$~t/ha ($z_1=0$)  & $20.1$ & $22.7$ & $20.3$ \\
        & $10$~t/ha ($z_1=1$) & $14.5$ & $22.5$ & $21.8$ \\
        & $20$~t/ha ($z_1=2$) & $20.8$ & $20.9$ & $19.7$ \\
        \midrule
        \multirow{3}{*}{Idere ($z_3=1$)}
        & $0$~t/ha ($z_1=0$)  & $25.2$ & $28.0$ & $28.2$ \\
        & $10$~t/ha ($z_1=1$) & $30.0$ & $19.2$ & $22.3$ \\
        & $20$~t/ha ($z_1=2$) & $28.5$ & $21.7$ & $27.5$ \\
        \midrule
        \multirow{3}{*}{Kano ($z_3=2$)}
        & $0$~t/ha ($z_1=0$)  & $32.8$ & $21.6$ & $27.3$ \\
        & $10$~t/ha ($z_1=1$) & $29.2$ & $22.5$ & $26.3$ \\
        & $20$~t/ha ($z_1=2$) & $22.4$ & $29.4$ & $30.9$ \\
        \bottomrule
    \end{tabular*}
\end{center}

Comparing these with the traditional analysis highlights its limitations: the ``non-significant two-way interaction'' reported in the original study actually results from positive and negative cancellation across accessions, as the strongly negative interactions in Idere and the strongly positive interactions in Kano offset each other when averaged. Likewise, faced with a significant three-way interaction, the original study could only offer a qualitative description of ``no consistent trend'', whereas the global conditional interaction vector proposed here translates it into actionable, accession-specific management strategies. For example, Idere requires frequent watering coupled with manure application to prevent crude protein loss. Kano benefits from high manure combined with longer watering intervals, which instead increases crude protein; and Awo-anekpa exhibits a ``dose-sensitive sign-reversal'' pattern. 
Most critically, the pronounced ``V-shaped'' trough observed in Awo-Anekpa at the intermediate manure rate under $3$-d watering, which drives positive conditional interactions at $10$~t/ha ($+5.4$ and $+7.1$) before reversing to negative values at $20$~t/ha, is precisely an intermediate-dose fluctuation that two-level endpoint designs would completely miss, underscoring the irreplaceable role of three-level contrasts in characterizing nonlinear responses.

\begin{center}
    \captionsetup[table]{skip=9pt}
    \captionof{table}{Conditional interaction effects of pig manure rate $\times$ watering interval on leaf crude protein content.}
    \label{tab:moringa}
    \begin{tabular*}{\linewidth}{@{\extracolsep{\fill}}lllll@{}}
        \toprule
        Conditional interaction component & Awo-anekpa ($z_3=0$) & Idere ($z_3=1$) & Kano ($z_3=2$)\\
        \midrule 
        $\hat{\tau}_{12}(1,1\mid z_3)$ & $+5.4$ & $-13.6$ & $+4.5$  \\
        $\hat{\tau}_{12}(1,2\mid z_3)$ & $+7.1$ & $-10.7$ & $+2.6$  \\
        $\hat{\tau}_{12}(2,1\mid z_3)$ & $-2.5$ & $-9.6$ & $+18.2$  \\
        $\hat{\tau}_{12}(2,2\mid z_3)$ & $-1.3$ & $-4.0$ & $+14.0$  \\
        \bottomrule
    \end{tabular*}
\end{center} 

\section{Conclusions} \label{sec:conclusions and discussion}

This paper develops a randomization-based causal inference framework for three-level full designs within the potential outcomes framework. By fixing the remaining factors at each level combination, CAMEs characterize level-specific causal effects relative to the baseline, while CAIEs quantify how these conditional main effects change across the levels of another factor. Using Kronecker products and orthogonal permutation matrices that reorder treatment combinations into contiguous blocks, the contrast representations for single- and two-factor designs extend systematically to general \(3^K\) full designs as zero-sum linear contrasts of finite-population average potential outcomes. Under equal-replication complete randomization, we prove that all CAME and CAIE linear contrast estimators are unbiased in finite samples and derive their exact variance matrices. To circumvent unidentifiable cross-treatment covariances, the proposed Neymanian variance estimator remains conservative in expectation and yields asymptotically normal estimators and standardized statistics, with limiting variances bounded above by unity. Numerical simulations confirm finite-sample unbiasedness, demonstrate that variance conservativeness diminishes at the \(3^{-K}\) rate as \(Q=3^K\) increases or as potential-outcome correlation approaches one, and verify the theoretical \(\sqrt{2}\) interval-width ratio of CAIE to CAME under equal within-cell variances. Although normal-approximation Wald intervals exhibit undercoverage at very small replication sizes, empirical coverage and type I error rates align closely with nominal levels at moderate replication sizes while maintaining stable detection power. 
Two applications to real experimental datasets demonstrate the practical value of characterizing low-order conditional causal effects in comparison with traditional ANOVA.
In the \(3^2\) Beijing You chicken trial, interval inference shows that both dietary Ca and NPP undergo pronounced magnitude shifts and conditional sign reversals across levels of the other mineral, with uniformly positive interaction components peaking at the intermediate dose combination. In the \(3^3\) \textit{Moringa oleifera} pot experiment, even when restricted to unbiased point estimation without within-group variances, decomposing conditional two-factor interactions across accessions uncovers intermediate-dose troughs and opposing synergistic and antagonistic patterns that cancel out in marginal two-way ANOVA. Together, reporting CAME and CAIE estimates provides granular causal evidence that two-level endpoint comparisons and marginal summaries fail to capture.

The present work focuses on conditional low-order effects under SUTVA and equal-replication complete randomization with fixed \(Q=3^K\) and \(r\to\infty\). Several directions merit future research. For example, to improve small-sample calibration when \(r\) is small, exact Fisher randomization tests can be integrated into the conditional contrast framework.  Moreover, extending the methodology to unequal replication, randomized block or split-plot designs, and covariate adjustment would broaden its applicability in agricultural, biomedical, and industrial experiments. Generalizing the algebraic contrast construction to higher-order interactions and \(3^{K-p}\) fractional factorial designs would enable scalable causal inference when full \(3^K\) experimentation is infeasible.

\section*{Conflict of interest}
The authors declare that they have no conflicts of interest.

\section*{Data Availability}
The data used in the case study are from \citet{yan2026calcium} and \citet{baiyeri2015growth}. The data are publicly available in the cited references.



\end{document}